\pdfoutput=1
\documentclass{article}

\usepackage{PRIMEarxiv}

\usepackage[utf8]{inputenc}
\usepackage[T1]{fontenc}
\usepackage{amssymb}
\usepackage{amsmath}
\usepackage{amsfonts}
\usepackage{booktabs}
\usepackage{multirow}
\usepackage{array}
\usepackage{tabularx}
\usepackage{float}
\usepackage{placeins}
\usepackage{nicefrac}
\usepackage{microtype}
\usepackage{graphicx}
\usepackage{xcolor}
\usepackage{xspace}
\usepackage{fancyhdr}
\usepackage[round]{natbib}
\usepackage{url}
\usepackage{xurl}
\usepackage{hyperref}
\hypersetup{colorlinks=true, linkcolor=blue, citecolor=blue, urlcolor=blue}
\hypersetup{pdftitle={Who Is Watching Now, LLM or Human? How People Supervise AI Agents Once Approval Is Automated},
  pdfauthor={Zihan Chen, Di Zhu, Lei Nico Zheng},
  pdfkeywords={human oversight, human-in-the-loop, agentic AI, LLM agents, coding agents, agent harness, permission prompts, approval fatigue, mixed-initiative interaction}}

\newcommand{\NTasks}{88,787}
\newcommand{\NSessions}{10,322}
\newcommand{\NRepos}{579}
\newcommand{\NCalls}{1,142,417}
\newcommand{\NDevs}{489}
\newcommand{\NTasksIdentified}{63,971}
\newcommand{\ShareTasksIdentified}{72}
\newcommand{\NTasksUnidentified}{24,816}
\newcommand{\NReposUnidentified}{235}
\newcommand{\NUnits}{724}
\newcommand{\FirstDay}{January 22, 2026}
\newcommand{\LastDay}{September 4, 2026}
\newcommand{\AutoShareApr}{6}
\newcommand{\AutoShareJun}{30}
\newcommand{\AutoShareAug}{62}
\newcommand{\AskShareFeb}{69}
\newcommand{\AskShareAug}{7}
\newcommand{\BypassShareFeb}{31}
\newcommand{\BypassShareAug}{31}
\newcommand{\NTasksDefault}{17,414}
\newcommand{\ShareTasksDefault}{19.6}
\newcommand{\NTasksAcceptEdits}{27,352}
\newcommand{\ShareTasksAcceptEdits}{30.8}
\newcommand{\NTasksPlan}{2,374}
\newcommand{\ShareTasksPlan}{2.7}
\newcommand{\NTasksAuto}{13,536}
\newcommand{\ShareTasksAuto}{15.2}
\newcommand{\NTasksBypass}{28,111}
\newcommand{\ShareTasksBypass}{31.7}
\newcommand{\TasksPerDevMed}{38}
\newcommand{\CallsPerTaskMed}{5}
\newcommand{\CallsPerTaskMean}{12.9}
\newcommand{\ShareGatedCalls}{57}
\newcommand{\ShareRiskyOfGated}{5.4}
\newcommand{\BaseCorrect}{45}
\newcommand{\BaseFail}{8.4}
\newcommand{\BaseReject}{2.0}
\newcommand{\NAdoptChoice}{114}
\newcommand{\NAdoptDefaultEra}{23}
\newcommand{\NAdoptAll}{137}
\newcommand{\NChoiceAsk}{49}
\newcommand{\NChoiceNoCheck}{10}
\newcommand{\NChoiceFew}{55}
\newcommand{\NChoiceZeroPre}{40}
\newcommand{\AskPreAskShare}{97}
\newcommand{\NoCheckPreBypassShare}{92}
\newcommand{\RefEditDefault}{13.5}
\newcommand{\RefEditAccept}{0.4}
\newcommand{\RefShellOtherDefault}{9.7}
\newcommand{\RateOrdCmdHumDef}{9.7}
\newcommand{\RateOrdCmdHumDefLo}{7.1}
\newcommand{\RateOrdCmdHumDefHi}{12.4}
\newcommand{\RateOrdCmdHumByp}{1.7}
\newcommand{\RateOrdCmdClsAuto}{1.7}
\newcommand{\RateOrdCmdClsAutoLo}{1.0}
\newcommand{\RateOrdCmdClsAutoHi}{2.4}
\newcommand{\RateOrdCmdHumAuto}{0.9}
\newcommand{\RatioOrdCmd}{0.18}
\newcommand{\RatioOrdCmdLo}{0.10}
\newcommand{\RatioOrdCmdHi}{0.27}
\newcommand{\RatioOrdCmdInv}{5.7}
\newcommand{\RateEditHumDef}{13.5}
\newcommand{\RateEditClsAuto}{0.1}
\newcommand{\RateRiskyHumDef}{16.2}
\newcommand{\RateRiskyHumDefLo}{8.4}
\newcommand{\RateRiskyHumDefHi}{24.2}
\newcommand{\RateRiskyClsAuto}{11.2}
\newcommand{\RateRiskyClsAutoLo}{8.4}
\newcommand{\RateRiskyClsAutoHi}{15.8}
\newcommand{\RatioRisky}{0.69}
\newcommand{\RatioRiskyLo}{0.43}
\newcommand{\RatioRiskyHi}{1.42}
\newcommand{\NBoot}{2,000}
\newcommand{\RatioOrdCmdIdentified}{0.17}
\newcommand{\RatioRiskyIdentified}{0.60}
\newcommand{\NGatedRefDefault}{944}
\newcommand{\ShareOrdOfGatedDefault}{96.2}
\newcommand{\ShareOrdOfRefDefault}{94.6}
\newcommand{\TypedEditShare}{40}
\newcommand{\TypedOrdCmdShare}{20}
\newcommand{\TypedRiskyShare}{22}
\newcommand{\FmtAllDef}{944}
\newcommand{\FmtTextDef}{276}
\newcommand{\FmtStopDef}{668}
\newcommand{\FmtTextShareDef}{29}
\newcommand{\FmtStopShareDef}{71}
\newcommand{\FmtTextShareAcc}{22}
\newcommand{\FmtStopShareAcc}{78}
\newcommand{\VcShareOfCalls}{9}
\newcommand{\VcShareOfRef}{24}
\newcommand{\VcRefRate}{20.5}
\newcommand{\NonVcRefRate}{6.8}
\newcommand{\EditWaitShareDefault}{39}
\newcommand{\EditWaitShareBypass}{4}
\newcommand{\EditWaitMedBypass}{0.05}
\newcommand{\EditNonRefusalHalf}{96.7}
\newcommand{\EditReqNOne}{12,693}
\newcommand{\EditNonRefusalOne}{96.5}
\newcommand{\EditNonRefusalFive}{94.8}
\newcommand{\EditRefuseShare}{3.5}
\newcommand{\EditRequestWaitMed}{10.4}
\newcommand{\NBlocks}{338}
\newcommand{\NBlockTasks}{263}
\newcommand{\NUnavailable}{137}
\newcommand{\NBlockWithCategory}{81}
\newcommand{\NBlockCategories}{27}
\newcommand{\SwPreRefOrdCmd}{9.8}
\newcommand{\SwPostBlkOrdCmd}{2.1}
\newcommand{\SwPairedOrdCmdN}{27}
\newcommand{\SwPairedOrdCmdLower}{21}
\newcommand{\ARTextDefN}{276}
\newcommand{\ARTextDefTasks}{220}
\newcommand{\ARTextDefContinue}{86}
\newcommand{\ARTextDefContinueLo}{82}
\newcommand{\ARTextDefContinueHi}{92}
\newcommand{\ARTextDefLaterAction}{77}
\newcommand{\ARTextDefStopPrompt}{14}
\newcommand{\ARTextDefStopEnd}{0}
\newcommand{\ARTextDefFirstContinue}{85}
\newcommand{\ARTextDefShellContinue}{87}
\newcommand{\ARStopDefN}{668}
\newcommand{\ARStopDefTasks}{625}
\newcommand{\ARStopDefContinue}{4}
\newcommand{\ARStopDefContinueLo}{3}
\newcommand{\ARStopDefContinueHi}{5}
\newcommand{\ARStopDefLaterAction}{3}
\newcommand{\ARStopDefStopPrompt}{92}
\newcommand{\ARStopDefStopEnd}{4}
\newcommand{\ARStopDefFirstContinue}{4}
\newcommand{\ARStopDefShellContinue}{5}
\newcommand{\ARClsN}{319}
\newcommand{\ARClsTasks}{247}
\newcommand{\ARClsContinue}{74}
\newcommand{\ARClsContinueLo}{63}
\newcommand{\ARClsContinueHi}{80}
\newcommand{\ARClsLaterAction}{68}
\newcommand{\ARClsStopPrompt}{23}
\newcommand{\ARClsStopEnd}{3}
\newcommand{\ARClsFirstContinue}{74}
\newcommand{\ARClsShellContinue}{74}
\newcommand{\ARGapTextVsStop}{82}
\newcommand{\ARGapTextVsStopLo}{78}
\newcommand{\ARGapTextVsStopHi}{89}
\newcommand{\ARGapTextVsCls}{12}
\newcommand{\ARGapTextVsClsLo}{4}
\newcommand{\ARGapTextVsClsHi}{24}
\newcommand{\ARBothDevs}{21}
\newcommand{\ARBothDevsHigher}{20}
\newcommand{\NStacksAsk}{47}
\newcommand{\NStacksNoCheck}{10}
\newcommand{\NStackTreatedPre}{5,676}
\newcommand{\NStackTreatedPost}{6,159}
\newcommand{\NStackControlDevsMed}{113}
\newcommand{\PostAskAutoMode}{50}
\newcommand{\PostAskStillAsk}{47}
\newcommand{\PostAskBypass}{2}
\newcommand{\PostAutoShareDevMed}{92}
\newcommand{\PostAutoShareDevQl}{42}
\newcommand{\PostAutoShareDevQh}{100}
\newcommand{\NSupportZeroOne}{47}
\newcommand{\NSupportFourFive}{12}
\newcommand{\NSupportSixSeven}{12}
\newcommand{\PreRefusalAsk}{4.0}
\newcommand{\DRefusalAskSE}{0.6}
\newcommand{\DRefusalAskLo}{\ensuremath{-}3.5}
\newcommand{\DRefusalAskHi}{\ensuremath{-}1.1}
\newcommand{\DRefusalNoCheckB}{\ensuremath{-}0.3}
\newcommand{\DRefusalNoCheckSE}{0.7}
\newcommand{\NRefusalObs}{661,322}
\newcommand{\PreTypedAsk}{0.9}
\newcommand{\DTypedAskB}{\ensuremath{-}0.8}
\newcommand{\DTypedAskSE}{0.3}
\newcommand{\DTypedAskLo}{\ensuremath{-}1.5}
\newcommand{\DTypedAskHi}{\ensuremath{-}0.2}
\newcommand{\PreStopWaitAsk}{3.1}
\newcommand{\DStopWaitAskB}{\ensuremath{-}1.5}
\newcommand{\DStopWaitAskSE}{0.5}
\newcommand{\PreInterruptAsk}{2.3}
\newcommand{\DInterruptAskB}{\ensuremath{-}0.1}
\newcommand{\DInterruptAskSE}{0.5}
\newcommand{\DInterruptAskLo}{\ensuremath{-}1.1}
\newcommand{\DInterruptAskHi}{0.8}
\newcommand{\PrePlanProposedAsk}{4.2}
\newcommand{\PrePlanFeedbackAsk}{1.0}
\newcommand{\DPlanFeedbackAskB}{0.0}
\newcommand{\DPlanFeedbackAskSE}{0.3}
\newcommand{\DPlanFeedbackAskLo}{\ensuremath{-}0.6}
\newcommand{\DPlanFeedbackAskHi}{0.7}
\newcommand{\PreIntOrPlanAsk}{3.3}
\newcommand{\DIntOrPlanAskB}{\ensuremath{-}0.1}
\newcommand{\DIntOrPlanAskSE}{0.6}
\newcommand{\DIntOrPlanAskLo}{\ensuremath{-}1.3}
\newcommand{\DIntOrPlanAskHi}{1.0}
\newcommand{\DPlenAskB}{0.110}
\newcommand{\DPlenAskSE}{0.064}
\newcommand{\PreCorrectAsk}{42.4}
\newcommand{\DCorrectAskB}{1.4}
\newcommand{\DCorrectAskSE}{2.7}
\newcommand{\DCorrectAskLo}{\ensuremath{-}3.9}
\newcommand{\DCorrectAskHi}{6.8}
\newcommand{\NCorrectObs}{590,668}
\newcommand{\DRejectAskB}{\ensuremath{-}0.1}
\newcommand{\DRejectAskSE}{0.5}
\newcommand{\DFailAskB}{\ensuremath{-}0.6}
\newcommand{\DFailAskSE}{1.0}
\newcommand{\DFailAskLo}{\ensuremath{-}2.6}
\newcommand{\DFailAskHi}{1.4}
\newcommand{\PreBigAsk}{11.4}
\newcommand{\DBigAskB}{5.6}
\newcommand{\DBigAskSE}{1.2}
\newcommand{\DBigNoCheckB}{8.3}
\newcommand{\DBigNoCheckSE}{2.9}
\newcommand{\RawRefusalPreN}{225}
\newcommand{\RawRefusalPreOf}{5,676}
\newcommand{\RawRefusalPreRate}{3.96}
\newcommand{\RawRefusalPostN}{120}
\newcommand{\RawRefusalPostOf}{6,159}
\newcommand{\RawRefusalPostRate}{1.95}
\newcommand{\RawTypedPreN}{51}
\newcommand{\RawTypedPreDevs}{9}
\newcommand{\RawTypedPostN}{15}
\newcommand{\RawTypedPostDevs}{4}
\newcommand{\NSwitchersBothSides}{37}
\newcommand{\LooRefusalLoAbs}{2.0}
\newcommand{\LooRefusalHiAbs}{2.8}
\newcommand{\SwAskRefPre}{7.1}
\newcommand{\SwAskRefPost}{4.5}
\newcommand{\SwAskBothN}{29}
\newcommand{\SwAskBothFall}{19}
\newcommand{\SwAskBothSame}{7}
\newcommand{\SwAskBothRise}{3}
\newcommand{\RefusalDropPct}{59}
\newcommand{\DRefusalAskAbs}{2.3}
\newcommand{\PretrendRefusalP}{0.36}
\newcommand{\PretrendInterruptP}{0.02}
\newcommand{\PretrendCorrectP}{0.04}
\newcommand{\PretrendBigP}{0.01}
\newcommand{\NDevLevel}{32}
\newcommand{\NPerm}{2,000}
\newcommand{\VRefusalSE}{0.8}
\newcommand{\VRefusalPermP}{$<$0.001}
\newcommand{\VRefusalNegN}{28}
\newcommand{\VInterruptB}{0.7}
\newcommand{\VInterruptSE}{0.9}
\newcommand{\VPlenB}{\ensuremath{-}0.005}
\newcommand{\VPlenSE}{0.063}
\newcommand{\VRefusalDropAbs}{4.0}
\newcommand{\DayRefusalsSE}{0.11}
\newcommand{\DayRefusalsPre}{0.64}
\newcommand{\DayCorrectionsB}{1.33}
\newcommand{\DayCorrectionsSE}{1.20}
\newcommand{\DayCorrectionsPre}{5.89}
\newcommand{\RMainInstrB}{\ensuremath{-}0.7}
\newcommand{\RMainInstrSE}{0.3}
\newcommand{\TopThreeShare}{33}
\newcommand{\NImputedDevs}{50}
\newcommand{\RImputedRefusalB}{\ensuremath{-}2.5}
\newcommand{\RImputedRefusalSE}{0.6}
\newcommand{\RTwfeRefusalB}{\ensuremath{-}2.5}
\newcommand{\RTwfeRefusalSE}{0.5}
\newcommand{\RobRefusalLoAbs}{2.0}
\newcommand{\RobRefusalHiAbs}{2.7}
\newcommand{\RobTypedLoAbs}{0.4}
\newcommand{\RobTypedHiAbs}{1.2}
\newcommand{\RobInterruptLo}{\ensuremath{-}0.3}
\newcommand{\RobInterruptHi}{0.6}
\newcommand{\RobInterruptMaxT}{1.0}
\newcommand{\RobPlanFeedbackLo}{0.0}
\newcommand{\RobPlanFeedbackHi}{0.3}
\newcommand{\RobCorrectLo}{0.1}
\newcommand{\RobCorrectHi}{4.0}
\newcommand{\RobCorrectMaxT}{1.3}
\newcommand{\NRobSpecs}{11}
\newcommand{\EarlyRefusalRateMed}{0.9}
\newcommand{\NHiRef}{24}
\newcommand{\NLoRef}{23}
\newcommand{\EarlyRefusalRateHi}{2.8}
\newcommand{\EarlyRefusalRateLo}{0.3}
\newcommand{\HRefusalHiB}{\ensuremath{-}2.9}
\newcommand{\HRefusalHiSE}{1.1}
\newcommand{\HRefusalLoB}{\ensuremath{-}1.5}
\newcommand{\HRefusalLoSE}{0.9}
\newcommand{\HTypedHiB}{\ensuremath{-}1.1}
\newcommand{\HTypedHiSE}{0.8}
\newcommand{\HTypedLoB}{\ensuremath{-}0.2}
\newcommand{\HTypedLoSE}{0.1}
\newcommand{\HInterruptHiB}{\ensuremath{-}0.5}
\newcommand{\HInterruptHiSE}{0.6}
\newcommand{\HPlanFeedbackHiB}{\ensuremath{-}0.2}
\newcommand{\HPlanFeedbackHiSE}{0.5}
\newcommand{\HCorrectHiB}{7.3}
\newcommand{\HCorrectHiSE}{3.6}
\newcommand{\HCorrectLoB}{\ensuremath{-}4.1}
\newcommand{\HCorrectLoSE}{2.7}
\newcommand{\HCorrectDiffB}{11.4}
\newcommand{\HCorrectDiffSE}{4.2}
\newcommand{\DayRefusalsDrop}{0.26}

\newcommand{\CodN}{437}
\newcommand{\CodNDefault}{276}
\newcommand{\CodNAccept}{161}
\newcommand{\CodTasks}{361}
\newcommand{\CodCompleteShare}{92}
\newcommand{\CodAgree}{88}
\newcommand{\CodKappa}{0.83}
\newcommand{\CodDirectAgree}{93}
\newcommand{\CodDirectKappa}{0.85}
\newcommand{\CodShareApproach}{43}
\newcommand{\CodShareScope}{10}
\newcommand{\CodShareSequence}{11}
\newcommand{\CodShareRisk}{1}
\newcommand{\CodNRisk}{5}
\newcommand{\CodShareDirect}{64}
\newcommand{\CodShareDirectTwo}{68}
\newcommand{\CodShareAsk}{33}
\newcommand{\CodShareDirectUnit}{66}
\newcommand{\CodShareDirectFirst}{64}
\newcommand{\CodShareDirectComplete}{65}
\newcommand{\CodDangerA}{16}
\newcommand{\CodDangerB}{23}
\newcommand{\CodDangerShareA}{4}
\newcommand{\CodDangerShareB}{5}
\newcommand{\CodDangerKappa}{0.81}
\newcommand{\CodNRiskyActions}{35}
\newcommand{\CodDangerOnRisky}{3}
\newcommand{\CodDirectContinue}{90}
\newcommand{\CodDirectContinueN}{155}
\newcommand{\CodDirectContinueOf}{172}
\newcommand{\CodSameCmdOf}{191}
\newcommand{\CodSameCmdN}{18}
\newcommand{\NxN}{400}
\newcommand{\NxPerGroup}{200}
\newcommand{\NxSameSession}{190}
\newcommand{\NxAgree}{83}
\newcommand{\NxKappa}{0.80}
\newcommand{\NxRedirectAgree}{90}
\newcommand{\NxRedirectKappa}{0.76}
\newcommand{\NxContinueRef}{11}
\newcommand{\NxContinueCmp}{26}
\newcommand{\NxNewRef}{10}
\newcommand{\NxNewCmp}{21}
\newcommand{\NxRedirectRef}{42}
\newcommand{\NxRedirectCmp}{16}
\newcommand{\NxRedirectDiff}{26}
\newcommand{\NxRedirectRefN}{85}
\newcommand{\NxRedirectCmpN}{33}
\newcommand{\NxRedirectDiffLo}{15}
\newcommand{\NxRedirectDiffHi}{34}
\newcommand{\NxRedirectUnitDiff}{13}
\newcommand{\NxRedirectUnitDiffLo}{3}
\newcommand{\NxRedirectUnitDiffHi}{24}
\newcommand{\NxRedirectUnitRef}{29}
\newcommand{\NxRedirectUnitCmp}{16}
\newcommand{\NxRedirectRefTwo}{46}
\newcommand{\NxRedirectCmpTwo}{17}

\newcommand{\MechMinEdits}{100}
\newcommand{\MechUnits}{37}
\newcommand{\MechEditsDefault}{19,977}
\newcommand{\MechEditsAccept}{34,536}
\newcommand{\MechRateDefault}{11.4}
\newcommand{\MechRateAccept}{0.3}
\newcommand{\MechHigherAsked}{21}
\newcommand{\MechLowerAsked}{2}
\newcommand{\MechTied}{14}
\newcommand{\MechMeanDiff}{11.7}
\newcommand{\MechMeanDiffLo}{6.4}
\newcommand{\MechMeanDiffHi}{18.4}

\newcommand{\EpN}{280}
\newcommand{\EpUnits}{60}
\newcommand{\EpTasks}{243}
\newcommand{\EpNDefault}{172}
\newcommand{\EpNAccept}{108}
\newcommand{\EpEarlierMed}{5}
\newcommand{\EpPriorAgree}{98}
\newcommand{\EpPriorKappa}{0.88}
\newcommand{\EpKindAgree}{97}
\newcommand{\EpKindKappa}{0.94}
\newcommand{\EpUptakeAgree}{98}
\newcommand{\EpUptakeKappa}{0.93}
\newcommand{\EpPriorNew}{88}
\newcommand{\EpPriorNewLo}{82}
\newcommand{\EpPriorNewHi}{92}
\newcommand{\EpPriorNewUnit}{88}
\newcommand{\EpPriorStated}{12}
\newcommand{\EpKindPref}{69}
\newcommand{\EpKindPrefLo}{59}
\newcommand{\EpKindPrefHi}{76}
\newcommand{\EpKindError}{20}
\newcommand{\EpKindErrorLo}{14}
\newcommand{\EpKindErrorHi}{28}
\newcommand{\EpKindWait}{9}
\newcommand{\EpUptakeFollow}{86}
\newcommand{\EpUptakeFollowLo}{82}
\newcommand{\EpUptakeFollowHi}{90}
\newcommand{\EpUptakeViolateN}{7}
\newcommand{\EpUptakeViolate}{2}
\newcommand{\EpUptakeText}{11}
\newcommand{\EpNewSpec}{64}
\newcommand{\EpRepair}{24}
\newcommand{\EpFollowOfActed}{97}
\newcommand{\EpNewSpecTwo}{65}
\newcommand{\EpNewSpecLo}{55}
\newcommand{\EpNewSpecHi}{71}
\newcommand{\EpFollowGivenError}{96}
\newcommand{\EpFollowGivenNewSpec}{93}
\newcommand{\EpFullHistoryN}{153}
\newcommand{\EpPriorNewFullHistory}{90}
\newcommand{\EpDirectOfRefusalsDef}{18}
\newcommand{\EpNewSpecOfRefusalsDef}{12}
\newcommand{\ApN}{122}
\newcommand{\ApUnits}{26}
\newcommand{\ApNDefault}{92}
\newcommand{\ApNAccept}{30}
\newcommand{\ApKappa}{0.98}
\newcommand{\ApDirect}{58}
\newcommand{\ApAsk}{39}
\newcommand{\ApShareApproach}{42}
\newcommand{\ApShareScope}{9}
\newcommand{\ApShareSequence}{7}
\newcommand{\ApTopUnitShare}{48}
\newcommand{\ApDirectUnit}{73}
\newcommand{\ApRateDef}{1.1}
\newcommand{\ApRanNAuto}{176,187}
\newcommand{\ApTextNAuto}{0}
\newcommand{\ApRanNByp}{217,292}
\newcommand{\ApTextNByp}{1}
\newcommand{\ApRateEditDef}{2.1}
\newcommand{\ApRateShellDef}{0.5}
\newcommand{\ApWaitMedNoText}{1.5}
\newcommand{\ApWaitMedTextDef}{39}
\newcommand{\CellN}{82,275}
\newcommand{\CellAllowPlainN}{81,239}
\newcommand{\CellAllowPlainRate}{987.4}
\newcommand{\CellAllowTextN}{92}
\newcommand{\CellAllowTextRate}{1.1}
\newcommand{\CellDeclinePlainN}{668}
\newcommand{\CellDeclinePlainRate}{8.1}
\newcommand{\CellDeclineTextN}{276}
\newcommand{\CellDeclineTextRate}{3.4}
\newcommand{\CellAllowShareOfText}{25}

\title{Who Is Watching Now, LLM or Human?\\How People Supervise AI Agents\\Once Approval Is Automated}

\author{
  Zihan Chen \\
  Stevens Institute of Technology \\
  Hoboken, NJ, USA \\
  \texttt{zchen61@stevens.edu} \\
  \And
  Di Zhu \\
  Stevens Institute of Technology \\
  Hoboken, NJ, USA \\
  \texttt{dzhu1@stevens.edu} \\
  \And
  Lei Nico Zheng \\
  University of Massachusetts Boston \\
  Boston, MA, USA \\
  \texttt{lei.zheng@umb.edu} \\
}

\begin{document}
\maketitle

\begin{abstract}
AI coding agents ask people to approve their actions through permission requests, also called approval prompts, and people approve almost all of them. One vendor calls the result approval fatigue. It now lets a classifier built on a large language model (LLM) decide in the person's place. A permission request asks whether an action may run. We ask what else developers did with it, and what changes when the decision is automated. We analyze \NTasks{} tasks and \NCalls{} tool calls from real sessions of Claude Code, covering the months in which its auto mode arrived. Refusals were rare, about \EditRefuseShare\% of inferred requests to edit a file. In \FmtTextShareDef\% of refusals in the default mode the developer typed text. Of the \CodN{} typed texts, \CodShareDirect\% tell the agent to change its approach, scope or sequence, and \CodDangerShareB\% mention a danger. Read against the session, \EpPriorNew\% of these redirecting texts state a requirement the developer had not given before, and \EpKindPref\% choose among options that would have worked. The agent's next relevant action followed the text in \EpUptakeFollow\% of cases. Developers also typed guidance while approving. Where the system did not ask, the same developers almost never refused. The classifier blocks ordinary commands \RatioOrdCmdInv{} times less often than people declined them, and a block carries no new instruction from the developer. Among \NStacksAsk{} developers who moved from ask-first modes to auto mode, the share of tasks with a refusal fell by \DRefusalAskAbs{} percentage points from \PreRefusalAsk\%. Interruptions and feedback on plans show no clear increase, and where the requirements go remains open. In mixed-initiative terms, a permission request is also an occasion to specify the work. Evaluations of automated approval and of human oversight of AI agents should measure the opportunities people keep to guide work before it happens.
\end{abstract}


\section{Introduction}

An AI coding agent edits files and runs commands on a developer's machine. By default it asks first, one action at a time, through a \emph{permission request}, and in practice people say yes. The vendor of one widely used agent reports that its users approve 97\% of these requests \citep{phillippi2026default}. It describes what so much approving leads to as approval fatigue, ``where people stop paying close attention to what they're approving'' \citep{hughes2026automode}. The remedy on offer is to automate the approval. In the agent's auto mode a classifier reads shell commands and other actions with outside effects before they run and allows or blocks them, ``acting as a substitute for a human approver'' \citep{hughes2026automode}. The mode was released in March 2026 and became the default for new sessions on most plans in August \citep{anthropic2026automode, phillippi2026default}.

The case for the remedy treats a permission request as an authorization check. The request asks whether an action may run, the answer is yes or no, and the measure of an approver, human or automated, is how well it sorts safe actions from unsafe ones. Research on security warnings and consent dialogs supports the worry about human approvers, since people habituate to dialogs they see often \citep{akhawe2013alice, bohme2010trained, vance2018tuning}. A record of a permission decision has the same shape: allowed or denied.

Human--computer interaction suggests that the record leaves something out. A request stops the agent and shows the next step, and the person's answer can carry more than a decision. Work on mixed-initiative interaction holds that a system should ask when it is unsure what the person wants, and that dialogue is how the uncertainty gets resolved \citep{horvitz1999principles}. Recent systems pause agents on purpose so that people can state a preference \citep{peng2025morae}, and recent models place confirmations so that people can catch an error and correct it \citep{zhou2026check}. A permission request pauses the agent for a different reason, because a rule requires authorization, but it creates the same occasion. A developer can use it to say ``not like that'' as easily as ``that is unsafe''.

What a developer adds at such a moment could be one of two things. It could serve the decision: explain the refusal, repeat an instruction the agent had already been given, or point out a mistake. A classifier that reads the conversation, with repair afterward, would then cover what the request did. Or it could be new: a requirement that the instructions had left open and that the concrete step brought to mind. Then no reading of the conversation could supply it, and automating the decision removes the occasion on which it was given. Field data can tell these apart.

We analyze \NTasks{} tasks and \NCalls{} tool calls from sessions of Claude Code in SWE-chat, a public dataset of real coding-agent sessions \citep{baumann2026swechat}, from \FirstDay{} to \LastDay. The period covers the arrival of auto mode: it ran almost no tasks in March and \AutoShareAug\% of tasks in August. The logs record the permission mode in force, every tool call, whether the person refused it and what they typed, and whether the classifier blocked it. We ask three questions.

\begin{description}
\item[RQ1] What did developers do with permission requests? Which actions did they refuse, what did they say, had they said it before, and what did the agent do with it?
\item[RQ2] How often does the classifier intervene, by kind of action, compared with people, and what follows when a step is declined by each?
\item[RQ3] Which recorded forms of intervention change around a developer's first use of automated approval?
\end{description}

On the first question, refusal was rare: \EditRefuseShare\% of the \EditReqNOne{} requests to edit a file that we can infer carry a refusal marker. In \FmtStopShareDef\% of refusals in the default mode the developer only declined, and the agent was told to wait. In \FmtTextShareDef\% the developer typed text while declining. Coded from the text alone, \CodShareDirect\% of the \CodN{} typed texts tell the agent to take another approach, narrow the scope or change the order of work; \CodShareAsk\% question the step or supply a fact; and \CodDangerShareB\% mention a danger. We then read each redirecting text in its episode. In \EpPriorNew\% of the \EpN{} episodes no earlier prompt in the session had stated what the text asks for, and \EpKindPref\% of the texts choose among options that would have worked, against \EpKindError\% that correct an error in the proposed step. The agent's next relevant action follows the text in \EpUptakeFollow\% of episodes and goes against it in \EpUptakeViolate\%. Developers also typed while approving: \ApN{} approved actions carry text, and \ApDirect\% of those texts tell the agent how to proceed. All of this depended on being asked. The same developers and repositories refused \MechRateDefault{} of every 1,000 file edits that were held for approval and \MechRateAccept{} of every 1,000 that ran without a request.

On the second question, the classifier blocks ordinary commands \RatioOrdCmdInv{} times less often than people declined them, and edits inside the project never reach it \citep{hughes2026automode}. After a classifier block the agent goes on in \ARClsContinue\% of cases, about as often as after a refusal with typed text (\ARTextDefContinue\%), and it does so without a new instruction from the developer.

On the third question, we follow \NStacksAsk{} developers who moved from ask-first modes to auto mode at different dates and compare each with developers who had not yet moved. The share of their tasks with a refusal falls by \DRefusalAskAbs{} percentage points, from \PreRefusalAsk\% before first use. Interruptions and feedback on plans show no clear increase. Where the requirements go remains open: the estimate for later corrections is imprecise.

The paper makes three contributions. First, it shows that a permission request does two jobs in one exchange. It asks whether an action may proceed, and it gives the developer an occasion to specify how the work should continue. Models of confirmation count the value of a pause in errors caught and its cost in time \citep{zhou2026check}; in our data most redirecting responses add a requirement before anything has gone wrong. Second, it sets a boundary for mixed-initiative design. The need for a person's input and the risk of an action vary separately, so a system that asks only where risk is high stops asking where input was being given, and we find no clear sign that developers recover the occasion by interrupting. Third, it turns this into a design and evaluation agenda: decide authorization and specification separately, and evaluate automated approval on the opportunities people keep to guide work before it happens as well as on the quality of its authorization decisions.

\section{Background and Related Work}

\subsection{Permission requests and their automation}

Coding agents act through tools: they read and edit files, run shell commands, and call external services. Most let the person choose how much the agent may do without asking. In the agent we study, the default mode asks before file edits and before commands that change state. A second mode also runs file edits and common filesystem commands without asking and asks before other commands. A plan mode has the agent propose a plan before it changes anything, and a bypass mode runs everything without asking \citep{anthropic2026permissionmodes}. Frameworks of agent autonomy describe a level at which the user's role is to approve an agent's consequential actions \citep{feng2025levels}.

Auto mode replaces the person with a classifier, which runs on one of the vendor's large language models (LLMs) \citep{hughes2026automode}. The vendor's description is direct about the motive. Users ``accept 93\% of them anyway'', so the requests cost attention and add little \citep{hughes2026automode}. In auto mode, ``actions that the classifier deems as safe proceed automatically, and risky ones get blocked, redirecting Claude to take a different approach'' \citep{anthropic2026automode}. Two details of the design matter for this paper. The classifier is asked about a subset of actions: ``File writes and edits inside the project directory are allowed without a classifier call'' \citep{hughes2026automode}, so it judges shell commands, external tools and the like. And a block does not return control to the person. The agent is told to continue with other work, and only ``if a session accumulates 3 consecutive denials or 20 total'' does the system ``stop the model and escalate to the human'' \citep{hughes2026automode}.

The published evaluations of the classifier concern safety. The vendor reports a 17\% miss rate on real overeager actions \citep{hughes2026automode} and a tester study in which ``human review caught just 13.6\% of dangerous commands, while auto mode caught 89\%'' \citep{phillippi2026default}. Independent work stress-tests the classifier on ambiguous operations tasks \citep{ji2026permissiongate}, attacks it with adversarial agents \citep{remedios2026redteam}, measures how often agents act beyond the request \citep{qu2026overeager}, and shows that permission checkers approve many out-of-scope actions unless the scope is spelled out \citep{yang2026scope}. All of these ask whether the classifier makes good authorization decisions.

\subsection{Decision points in recent work on agents}

Recent HCI work on agents treats the moments at which a person can step into an agent's work as a design variable, and this paper joins that discussion. Four lines are closest.

The first asks when an agent should pause for confirmation. \citet{zhou2026check} model confirmation in multi-step tasks as a scheduling problem: confirming every step is tedious, confirming only at the end lets one error cascade, and the best placement minimizes the time spent on confirmation, diagnosis, correction and redoing. Their correction step is the time for the user to say what went wrong with an action and give the agent updated instructions. An instruction enters that model as the repair of a mistake that has been made. Our data concern an instruction given earlier, attached to the refusal of a step that has not run. They let us ask whether such an instruction repairs a mistake at all.

The second asks what a pause is for. \citet{peng2025morae} have a web agent pause at decision points so that blind and low-vision users can choose among options the agent would otherwise pick for them, and find that users select options that better match their preferences. A pause designed to elicit a choice does elicit it. \citet{chen2026oversight} compare four oversight strategies for computer-use agents and find that even when control arrived at the right moment, users judged whether the agent acted correctly, not whether the action was safe. A safeguard prompts a judgment about the task. Frameworks of autonomy accordingly distinguish a user who is consulted from a user who approves \citep{feng2025levels}. What these studies leave open is what people communicate back at a pause that a permission rule created, in ordinary work, and what becomes of it.

The third builds channels for steering. \citet{feng2026cocoa} let people interleave planning and execution in a collaborative plan, so that plans can adjust after partial execution, and find that this supports steering without loss of ease of use. \citet{shukla2026hedwig} have a coding agent learn guidelines from developers' decisions and feedback and adjust its autonomy across sessions.

The fourth describes how developers supervise coding agents. A controlled study finds that agents reduce effort and that people need to understand what the agent did \citep{chen2026codewithme}, and earlier work models the time costs of checking suggestions \citep{mozannar2024reading}. Interviews find four kinds of oversight work, namely control set in advance, co-planning, monitoring during the run and review afterward; developers in that study rarely monitored agents in real time, and one described having to stop and restart an agent that would not be redirected \citep{dhanorkar2026oversight}. Practitioners ask permission systems to ``distinguish rejecting a single action from rejecting an entire approach'' \citep{salerno2026permission}, many approve some kinds of action without close review even while reviewing code carefully \citep{wu2026approval}, and supervising an agent involves stages of work beyond approval \citep{park2026delegation}. These studies establish what developers say about permission decisions, and logs can show what they do at them.

Large-scale log evidence is recent and has not looked inside the permission request. Vendor reports show that experienced users ``auto-approve more frequently, but interrupt more often'' \citep{mccain2026autonomy}, that people make most planning decisions and few execution decisions \citep{hitzig2026expertise}, and that tasks handed to agents are getting longer \citep{johnston2026codex}. In public data, \citet{baumann2026swechat} release the sessions we use and describe how often users push back, and \citet{tang2026fail} catalog the ways agents fail their users. \citet{salle2026compaction} show that instructions about how to work are the ones most easily lost when an agent's context is compacted. None of this work examines what people refuse at a permission request, what they say when they do, whether it was already in their instructions, or what the agent does with it.

\subsection{A permission request as a decision point}

We take our lens from mixed-initiative interaction. \citet{horvitz1999principles} treats the coupling of automation and direct manipulation as a matter of who holds the initiative. An automated partner should act, ask or wait according to how uncertain it is about the person's goal, what a wrong guess would cost, and what the interruption costs the person's attention; dialogue is the means of resolving the uncertainty. Work on collaborative dialogue adds a distinction that we need. \citet{chucarroll1997tracking} separate \emph{task initiative}, the lead in developing the plan, from \emph{dialogue initiative}, the lead in the conversation, and contrast two replies to a proposal: one only conveys that the proposal is invalid, the other proposes what to do instead. Only the second takes the task initiative.

Our unit of analysis is one proposed action and the response it invites. A permission request opens such a decision point for a reason that has nothing to do with uncertainty about the person's goal: a rule says that this kind of action needs authorization. But the request has the form of the dialogue Horvitz describes. The agent stops, shows the step it is about to take, and waits for an answer. In the agent we study the answer has two parts, a decision on this step and, optionally, text (Table~\ref{tab:responses}). The person can allow the step or decline it, and in either case can type something for the agent to read. The option to type while approving was added in version 2.1.7 of the product \citep{anthropic2026changelog}, and such texts appear in our data from January 2026. What the harness does after the answer is a further design choice, taken up in Section~\ref{sec:markers}.

\begin{table}[t]
\centering
\caption{The responses a permission request invites. Counts are gated actions with a recorded outcome in the default mode (\CellN{} actions), per 1,000 in parentheses.}
\label{tab:responses}
\small
\begin{tabular}{lll}
\toprule
Decision on the step & No text & With typed text \\
\midrule
Allow & Allow: \CellAllowPlainN{} (\CellAllowPlainRate) & Allow and add: \CellAllowTextN{} (\CellAllowTextRate) \\
Decline & Decline: \CellDeclinePlainN{} (\CellDeclinePlainRate) & Decline and redirect: \CellDeclineTextN{} (\CellDeclineTextRate) \\
\bottomrule
\end{tabular}
\end{table}

A decision point that the \emph{person} opens, by interrupting, differs on each feature. The person must stop an agent that is moving, without a preview of the step, and then say what they want. Automating approval removes the decision points the system opens and leaves the kind the person opens.

\subsection{Two accounts of what a response adds}

What that removal costs depends on what the responses carried, and two accounts disagree.

\paragraph{The authorization account.} A permission request asks whether an action may run, and its answer is yes or no. Usable-security research has studied warnings and permission dialogs on these terms for two decades. People click through browser warnings at rates that depend on design and frequency \citep{akhawe2013alice, egelman2008warned}. Few read install-time permission requests \citep{felt2012android}. Repeated exposure to consent dialogs trains acceptance \citep{bohme2010trained}, and the habituation is visible in neural and behavioral measures and grows over weeks \citep{anderson2015polymorphic, vance2018tuning}. Clinicians override most drug-safety alerts \citep{vandersijs2006overriding}. The vendor reads its users' high approval rates the same way, as ``approval fatigue'' \citep{hughes2026automode}, and its classifier is built to match: it infers from the conversation what the user has authorized. On this account, whatever a person adds when declining is in service of the decision. It explains the veto, enforces an instruction the agent had already been given, or points out an error, which is how models of confirmation count an instruction as well \citep{zhou2026check}. A classifier that reads the conversation, with repair afterward where needed, then covers what the request did.

\paragraph{The specification account.} On the mixed-initiative view, a concrete proposal can expose a choice that the instructions left open, and the pause lets the person settle it. The person takes the task initiative: the response says how the work should go. What is added is then new to the conversation. It is a requirement that no reading of the earlier instructions could supply, and automating the decision removes the occasion on which it was given. The vendor's own figures hint that people direct work at decision points: ``when Claude presents a plan for approval, users reject 39\% of them. But for individual permissions requests, the rejection rate is only 3\%'' \citep{phillippi2026default}.

The accounts are not exclusive, and one response can do both jobs. They part on an observable. For each refusal that tells the agent what to do, had the developer already said so in the session, and does the text correct an error in the proposed step or choose among options that would have worked? If most such texts restate earlier instructions or correct errors, the request is how developers enforce boundaries they have already set, and the design priority is better enforcement and explanation. If most add requirements that were not in the session and choose among workable options, the request is a channel of specification, and a system that asks only where risk is high stops asking where input was being given. Either result would be informative, and before reading the texts we could not say which to expect.

Three further observations describe what each interaction path makes possible; they follow in part from how the interface is built, and we report them as descriptions. First, where the system does not ask, a response of this kind has no occasion, so we compare the same developers where they are asked and where they are not. Second, the harness tells the agent to wait after a refusal without text and does not after a refusal with text, so we follow what the agent does on each path and, for refusals that redirect, whether its next relevant action follows the text. Third, a classifier applies a policy about harm and authorization, so it need not intervene where people did; we compare how often each does.

\subsection{An open question: where specification goes}

If the specification account holds, a further question follows that neither account settles: where do such requirements go once the request is gone? They could move forward into longer opening prompts and plans, or backward into corrections after the agent hands back, which is the hopeful reading of automation in which the person moves up a level \citep{sheridan1992telerobotics, shneiderman2020human}. The telemetry of experienced users, who approve automatically more often and also interrupt more often \citep{mccain2026autonomy}, suggests that interruption is where they could go during a run. Or they could shrink, as human-factors research on monitoring would expect: people do poorly at overseeing automation that seldom needs them \citep{bainbridge1983ironies, parasuraman1997humans, parasuraman2010complacency} and lose track of its state \citep{endsley1995outofloop, endsley2017autonomy}, an argument that has been extended to generative AI \citep{simkute2024ironies}. A requirement that a concrete step brings to mind may also never come to mind without it. We examine the channels that the logs record, namely interruptions, plan feedback, prompt length and later corrections, and report what each shows.

\section{Setting and Data}

\subsection{Sessions, tasks and tool calls}

We use SWE-chat, a public dataset of coding-agent sessions that developers recorded while working in open-source repositories and chose to share \citep{baumann2026swechat}. The sessions are real work: the developers picked their own tasks, tools and settings, and nobody assigned conditions. We keep the sessions of one agent, Claude Code, because its logs record the permission mode and its vendor deployed an automated approver during the period. The analysis covers \NSessions{} sessions in \NRepos{} repositories between \FirstDay{} and \LastDay.

We divide each session into \emph{tasks}. A task is one prompt typed by the developer, together with everything the agent does until the developer types the next prompt. Throughout, \emph{prompt} means what the developer types, and \emph{permission request} means the agent's question about a pending action. A task is therefore a stretch of the agent's work between two of the developer's messages; it is as long as the developer lets it run. Messages that the harness or the developer's tooling inserts, such as command output, notifications and context summaries, do not start a task. A session that is resumed or copied repeats its earlier prompts in the log. We keep one copy of each prompt, the one whose following prompt is recorded when the copies differ in this respect. This leaves \NTasks{} tasks containing \NCalls{} tool calls. The median task has \CallsPerTaskMed{} tool calls (mean \CallsPerTaskMean).

\paragraph{Who the developers are.} The dataset attributes a session to a developer through the commits linked to it. \ShareTasksIdentified\% of tasks (\NTasksIdentified) carry such an identifier, and they come from \NDevs{} developers, with a median of \TasksPerDevMed{} tasks each. The other \NTasksUnidentified{} tasks, in \NReposUnidentified{} repositories, have no linked commit and no identifier. We use all tasks to describe what is refused and blocked, and the identified tasks wherever an analysis follows a developer over time. For intervals we resample \NUnits{} units: a developer, or the repository for unidentified tasks.

\subsection{Permission modes}

Each prompt carries the permission mode in force when it was sent, and the log records every change of mode in between, so each tool call can be assigned the mode under which it was issued. Table~\ref{tab:modes} lists the modes and their share of tasks. We refer to the default, accept-edits and plan modes together as \emph{ask-first} modes, since in each the person is asked before most state-changing commands run. The bypass mode has no checks, and auto mode has the classifier.

\begin{table}[t]
\centering
\caption{Permission modes of the agent and their share of the \NTasks{} tasks. Mode names follow the product documentation.}
\label{tab:modes}
\small
\begin{tabular}{llrr}
\toprule
Mode & Who decides whether an action runs & Tasks & Share (\%) \\
\midrule
Default & The person, for file edits and state-changing commands & \NTasksDefault & \ShareTasksDefault \\
Accept edits & The person, for most state-changing commands; edits run & \NTasksAcceptEdits & \ShareTasksAcceptEdits \\
Plan & The person accepts or declines a plan before any change & \NTasksPlan & \ShareTasksPlan \\
Auto & A classifier; edits inside the project run unchecked & \NTasksAuto & \ShareTasksAuto \\
Bypass & Nobody; everything runs & \NTasksBypass & \ShareTasksBypass \\
\bottomrule
\end{tabular}
\end{table}

\begin{figure}[t]
\centering
\includegraphics[width=\linewidth]{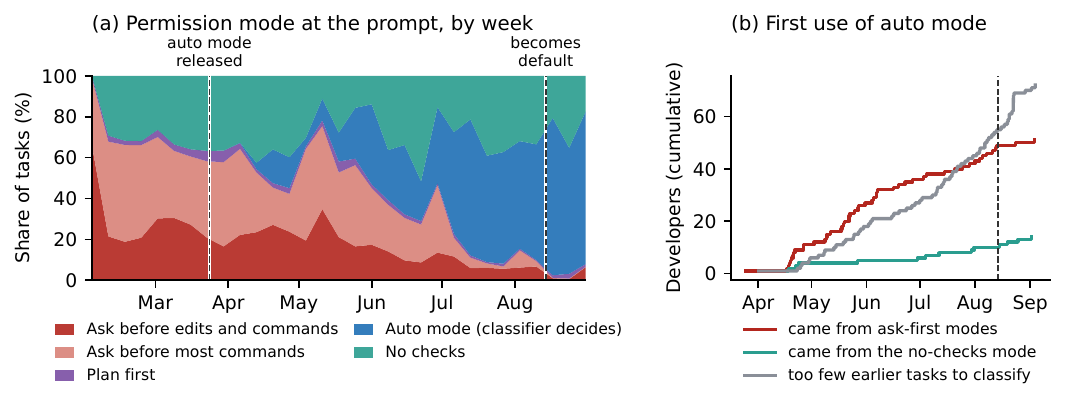}
\caption{The arrival of automated approval. (a) Share of tasks by the permission mode in force at the prompt, by week. The dashed lines mark the release of auto mode and the date it became the default for new sessions. (b) Cumulative number of identified developers who have used auto mode, by the modes they used before.}
\label{fig:adoption}
\end{figure}

Figure~\ref{fig:adoption}a shows the shift over the period. In February the ask-first modes carried \AskShareFeb\% of tasks and the bypass mode \BypassShareFeb\%. Auto mode was released on March 24. It carried \AutoShareApr\% of tasks in April, \AutoShareJun\% in June and \AutoShareAug\% in August, by which time the ask-first modes were down to \AskShareAug\%. The bypass mode held its share (\BypassShareAug\% in August): auto mode displaced asking, not the absence of checks.

\subsection{Kinds of action}

We sort tool calls into kinds by what they can change (Appendix~\ref{app:classes} gives the rules). A \emph{file edit} writes or modifies a file. Shell commands are split four ways. A \emph{read-only command} inspects without changing, and the agent runs it without asking in every mode. A \emph{destructive command} deletes or overwrites work or shared state, for example a forced deletion, a hard reset of version history or a forced push. An \emph{outward-facing command} has effects beyond the developer's machine: it pushes, publishes, deploys or writes to a shared service. Every other shell command is an \emph{ordinary command}: building, testing, installing, committing locally. All remaining calls, such as searches, reads and calls to other tools, are grouped as \emph{other tools}.

File edits and the three kinds of state-changing command are the \emph{gated actions}: the ones a person in an ask-first mode can be asked to approve. They are \ShareGatedCalls\% of all calls. Destructive and outward-facing commands together are \ShareRiskyOfGated\% of gated actions. The sorting is by the form of the action. We use these kinds to organize the comparison and rely on what developers typed to say what a refusal was about.

\subsection{Refusals, blocks, interruptions and plans}
\label{sec:markers}

\paragraph{Refusal markers.} The harness writes a fixed message into the log when a person declines a call, either by denying a permission request or by canceling the call while it is pending. The log does not distinguish the two, so we speak of a \emph{refusal marker} and, for brevity, of a refusal. Counts are per issued call. In the bypass mode nobody is asked, so its refusals are cancellations only.

\paragraph{What the agent is told.} When a person declines a call, the harness returns one of three results to the agent. If the person only declines, the result tells the agent to stop and wait for the user. If the person types text while declining, the result carries the text, introduced either as what the user said about how to proceed or as the reason for the rejection, and it does not tell the agent to stop. We call the first a \emph{stop-and-wait refusal} and the other two \emph{refusals with typed text}. The continuation rule is thus part of the interface: the harness asks for a wait on one path and not on the other. For the first content coding we worked from the first 400 characters of each result, which leaves about 200 for the developer's words; the episode coding described below uses the full text.

\paragraph{Text typed with an approval.} A person who allows a step can also type text. The log then holds the text as a second block in the message that returns the action's result. We count such a block as \emph{text typed with an approval} when the action is a gated action in the default or accept-edits mode that ran and carries no refusal marker. The same form of message is almost absent where nobody is asked: \ApTextNAuto{} of \ApRanNAuto{} gated actions that ran in auto mode carry one, and \ApTextNByp{} of \ApRanNByp{} in the bypass mode.

\paragraph{Blocks.} A second fixed message marks a call that the auto mode classifier denied. We count these as \emph{blocks by the classifier}: \NBlocks{} blocks in \NBlockTasks{} tasks. A further \NUnavailable{} calls were held because the classifier could not be reached; we set these aside, since they are not judgments.

\paragraph{Interruptions.} The log also marks the moments at which the person stops the agent while it is working. We count these as \emph{interruptions}. Declining a pending call writes a similar marker, which we count with refusals and not here.

\paragraph{Plans.} In any mode the agent can propose a plan and wait. The person accepts it or declines it, and can type feedback when declining. We record for each task whether a plan was proposed, whether one was declined, whether a decline carried typed feedback, and whether the result states that the user approved a plan.

\paragraph{Requests for file edits.} For file edits we can infer the request itself. An edit completes in a few hundredths of a second when nothing intervenes (the median is \EditWaitMedBypass{} seconds in the bypass mode), so an edit whose result arrives a second or more after the call was waiting for the person. In the default mode \EditWaitShareDefault\% of edits wait, against \EditWaitShareBypass\% in the bypass mode. We treat an edit in the default mode that waited at least one second, or that carries a refusal marker, as an inferred request, and vary the threshold from half a second to five seconds.

\subsection{What the person says next}

SWE-chat labels each developer prompt by whether it pushes back on the agent's previous work: a \emph{correction} redirects or adjusts it, a \emph{failure report} says it did not work, a \emph{rejection} dismisses it, and the rest are no pushback. The dataset's authors assigned the labels with a language model from the transcript and report 79\% agreement with hand labels on the binary distinction and 67\% on the four classes \citep{baumann2026swechat}. Across all tasks that have a next prompt, \BaseCorrect\% are followed by a correction, \BaseFail\% by a failure report and \BaseReject\% by a rejection. We use these labels as outcomes in the adoption analysis and report their intervals. Where the argument turns on what a developer meant, we code the text itself under a written codebook.

\subsection{Content coding}
\label{sec:coding}

Four coding studies establish what developers said at permission requests and what became of it. Appendix~\ref{app:coding} gives the codebooks.

\emph{Text typed with a refusal.} We took every refusal of a gated action in the default and accept-edits modes that carried typed text: \CodN{} texts in \CodTasks{} tasks, \CodNDefault{} from the default mode and \CodNAccept{} from the accept-edits mode. Each text was coded twice, independently, under a written codebook, with one of seven codes. Three give the agent a direction, and we call them \emph{direct redirection}: the text tells the agent to take another \emph{approach}, narrows the \emph{scope}, or changes the \emph{sequence} (something else first, wait, or the developer takes over). The other four are a \emph{doubt or question}, \emph{information}, a \emph{risk} given as the reason, and \emph{other}. Each coding pass saw the text only, in shuffled order, without the action it answered. The two passes agree on \CodAgree\% of texts (Cohen's $\kappa=\CodKappa$), and on \CodDirectAgree\% for whether a text is a direct redirection ($\kappa=\CodDirectKappa$). Because a text can redirect and also mention a danger, two further independent passes flagged every text that names or clearly implies a danger: loss of work or data, exposure of secrets or private information, security or access, or harmful effects on shared or production systems ($\kappa=\CodDangerKappa$).

\emph{The next prompt after a refusal.} Stop-and-wait refusals carry no text, so for these we code what the developer said next. We sampled \NxPerGroup{} tasks in the same two modes that contain a refusal of a gated action with no typed text and are followed by another prompt. Each was paired with a comparison task that has a gated action and no refusal, from the same session where possible (\NxSameSession{} of \NxPerGroup{} pairs). The \NxN{} next prompts were coded twice, independently, in shuffled order and without the group, with the same codes plus three: the prompt reports a \emph{failure}, tells the agent to \emph{continue}, or makes a \emph{new request}. The passes agree on \NxAgree\% of prompts ($\kappa=\NxKappa$) and on \NxRedirectAgree\% for direct redirection ($\kappa=\NxRedirectKappa$).

\emph{Refusal episodes.} The first study codes a text without its context, so it cannot say whether the developer had asked for the same thing before, or what the agent did afterward. We therefore took the \EpN{} texts that the first pass of that study coded as direct redirection: \EpNDefault{} from the default mode and \EpNAccept{} from the accept-edits mode, in \EpTasks{} tasks from \EpUnits{} developers and repositories. We assembled each episode from the full transcript. It shows the developer's earlier prompts in the session (the first prompt and the five most recent, with the prompt that started the task), the agent's last words before the proposal, and the proposed action. It then shows the full typed text and the agent's words and tool calls up to the developer's next prompt. The median episode has \EpEarlierMed{} earlier prompts, and for \EpFullHistoryN{} episodes every earlier prompt was shown. Each episode was coded twice, independently, on three questions. \emph{Prior}: had an earlier prompt stated the requirement that the text expresses? \emph{Kind}: does the text correct an error in the proposed step, state a preference among options that would have worked, tell the agent to wait or yield, or only ask or inform? \emph{Uptake}: does the agent's next action that bears on the text follow it, go against it, or does the agent only reply in words? Uptake is judged on substance, so a different command that does the declined thing again counts as going against the text. The passes agree on \EpPriorAgree\% of episodes for prior ($\kappa=\EpPriorKappa$), \EpKindAgree\% for kind ($\kappa=\EpKindKappa$) and \EpUptakeAgree\% for uptake ($\kappa=\EpUptakeKappa$).

\emph{Text typed with an approval.} There are \ApN{} texts typed with an approval, \ApNDefault{} in the default mode and \ApNAccept{} in the accept-edits mode. They come from \ApUnits{} developers and repositories, one of which accounts for \ApTopUnitShare\% of them. Each was coded twice, independently, with the seven codes of the first study adapted to an approved step ($\kappa=\ApKappa$).

In all four studies we report the first pass and give the second alongside. The comparison in the second study covers tasks that have a next prompt.

\subsection{Ethics}

SWE-chat was collected from developers who opted into public logging of their sessions, in repositories whose licenses allow redistribution, with personal information removed by the dataset's authors, who describe the review of that collection \citep{baumann2026swechat}. The developers did not consent to this study in particular. We use the second release of the dataset under its license, which permits reuse with attribution, as a secondary analysis of public records. We use developer and repository identifiers only to group records, report aggregates, quote no developer text, paraphrase where an example is needed, and name no developer or repository.

\section{Method}
\label{sec:method}

The three questions call for three analyses. The first two describe what people refuse, what they say and what becomes of it, and what the classifier blocks, on all the data. The third follows developers across their first use of auto mode.

\subsection{What is refused, what is said, and what follows (RQ1, RQ2)}

\paragraph{Rates.} For each kind of action and each permission mode we count issued calls, refusal markers and classifier blocks, and report refusals per 1,000 calls. The main contrast is between the person in the default mode, who is asked about edits and commands, and the classifier in auto mode. We also report the accept-edits mode, in which the person is asked about most commands and not about edits, and the bypass mode, in which nobody is asked. Rates are computed over calls, so active developers weigh more; intervals come from resampling units \NBoot{} times. Because a comparison across modes also compares different developers, we repeat it within the developers who moved from ask-first modes to auto mode: their own refusals before against the classifier's blocks on their own work afterward. These rates describe how often each party intervenes.

\paragraph{What refusals say.} The content coding described in Section~\ref{sec:coding} gives the share of typed texts of each kind, and the share of next prompts that redirect the work after a refusal and after its paired comparison task. For the difference we resample pairs by unit, and we also report the difference with each unit weighted equally.

\paragraph{What a redirecting text adds, and its uptake.} The episode coding gives, for the texts that redirect, the share that state a requirement not given earlier in the session, the share that state a preference among workable options, and the share that the agent's next relevant action follows. We call a text a \emph{new specification} when it is both: not stated earlier, and a preference among workable options. Intervals come from resampling developers and repositories, and we repeat the shares with each unit weighted equally and for the episodes whose whole history of prompts was shown. For text typed with an approval we report its rate per 1,000 approved gated actions by permission mode and the share of each code.

\paragraph{What follows a refusal.} We take every refusal of a gated action by a person in the default mode, split into stop-and-wait refusals and refusals with typed text, and every block of a gated action by the classifier in auto mode. A refusal or block reaches the agent as the result of the call, so we look at what the log records after that result and before the developer's next prompt. We record whether the agent issues another call, and whether a further gated action goes ahead, meaning that it has a recorded result that is not a refusal or a block. A reply from the developer ends the task, so the measure describes who acts next. The three results differ in what they tell the agent, so the comparison is between interaction paths.

\subsection{What changes around first use (RQ3)}

\paragraph{First observed use.} A developer's first observed use of auto mode is their first task that runs, wholly or partly, in that mode. Of the \NAdoptAll{} identified developers who ever use it, \NAdoptChoice{} first do so before August 14, 2026, the date on which it became the default for new sessions on most plans \citep{phillippi2026default}. We end the analysis window on August 13 and treat the \NAdoptDefaultEra{} later first uses as not yet adopted. Before that date a developer had to turn the mode on, although its availability also depended on their plan and their organization's settings. First use is staggered from late March to mid-August (Figure~\ref{fig:adoption}b).

\paragraph{Where developers came from.} What auto mode changes depends on what it replaces. For a developer who had been working in ask-first modes it removes most requests. For a developer who had been working in the bypass mode it removes nothing and adds a check. We classify adopters with at least ten earlier tasks by the mode of those tasks: \NChoiceAsk{} had sent at least half of them in ask-first modes (on average \AskPreAskShare\%) and \NChoiceNoCheck{} had not (on average \NoCheckPreBypassShare\% in the bypass mode). The other \NChoiceFew{}, of whom \NChoiceZeroPre{} have no earlier task, cannot be classified. We call the first group \emph{switchers}.

\paragraph{Stacked comparison.} Two-way fixed effects can mislead when adoption is staggered, because developers who have already adopted are used as comparisons for later adopters \citep{goodmanbacon2021difference, sun2021estimating, callaway2021difference, roth2023trending}. We therefore build one stack per switcher, following the stacked event-by-event design of \citet{cengiz2019effect}. A stack holds the switcher's tasks in the eight weeks before and the eight weeks after first observed use. It also holds the tasks sent in the same sixteen weeks by every identified developer with at least twenty tasks who had not used auto mode by the end of that window. Within the stacked data we estimate
\begin{equation}
y_{its} = \alpha_{is} + \gamma_{w(t)s} + \beta\,\mathrm{Post}_{its} + \varepsilon_{its},
\end{equation}
where $i$ is a developer, $t$ a task and $s$ a stack; $\alpha_{is}$ and $\gamma_{w(t)s}$ are developer and calendar-week effects specific to the stack; and $\mathrm{Post}$ marks the switcher's tasks from first observed use on. The coefficient $\beta$ compares the change in a switcher's tasks with the change over the same weeks among developers who had not adopted. Week effects absorb what moves for everyone, including new model versions and changes to the agent. Standard errors are clustered by developer, which accounts for a comparison developer appearing in several stacks. Of the \NChoiceAsk{} switchers, \NStacksAsk{} have at least twenty tasks in the analysis window and enter the estimation, with \NStackTreatedPre{} of their tasks before and \NStackTreatedPost{} after first use, and a median of \NStackControlDevsMed{} comparison developers per stack. \NSwitchersBothSides{} switchers have tasks on both sides of first use inside the window and identify the estimate. We estimate the same model for the \NStacksNoCheck{} adopters who came from the bypass mode.

After first observed use, switchers send \PostAskAutoMode\% of their prompts in auto mode, \PostAskStillAsk\% in ask-first modes and \PostAskBypass\% in the bypass mode. The median switcher runs \PostAutoShareDevMed\% of tasks at least partly in auto mode (interquartile range \PostAutoShareDevQl\% to \PostAutoShareDevQh\%). The estimates therefore describe the change around first use under mixed exposure, for developers who use the mode for about half of their work. Support thins with time: \NSupportZeroOne{} switchers have tasks in the first two weeks after first use, \NSupportFourFive{} in weeks four and five, and \NSupportSixSeven{} in weeks six and seven.

\paragraph{Outcomes.} We group outcomes by where a developer's instructions about the work could show up. \emph{At decision points during the run}: a refusal marker on a gated action, a refusal with typed text, an interruption, and either a refusal marker or an interruption. \emph{Plans}: a plan proposed, declined, declined with typed feedback, or accepted. \emph{Before and after the run}: the length of the prompt, and whether the next prompt is labeled a correction, a rejection or a failure report or contains failure wording. \emph{Work between prompts}: tool calls and gated actions before the next prompt, and whether there are thirty or more calls. Binary outcomes are shares of tasks. Counts enter as the logarithm of one plus the count, and coefficients on them are in log points.

An event-study version replaces $\mathrm{Post}$ with indicators for two-week bins around first use, with the two weeks before as the reference, and we test whether the bins before first use are jointly zero.

\paragraph{Developer-level estimate.} Task-level estimates give more weight to developers with more tasks, and three switchers account for \TopThreeShare\% of the switchers' tasks. We add an estimate in which each switcher counts once: the change in the outcome's mean from before to after first use in the switcher's stack, minus the average change among the comparison developers in that stack. We require five tasks on each side for the switcher and for each comparison developer, which leaves \NDevLevel{} switchers. We report the mean of these differences with its standard error and a permutation $p$-value: we replace each switcher by one of its own comparison developers drawn at random, recompute the mean, and repeat \NPerm{} times. The test treats a switcher and its comparison developers as exchangeable within a window, and we report it alongside the clustered standard errors.

\paragraph{Counts per day.} A share per task can stay flat while the number of tasks changes. We therefore also aggregate each developer's tasks by calendar day within the stacks and estimate the change in the number of refusal markers, refusals with typed text, interruptions and corrections per active day.

\paragraph{Checks.} We repeat the main estimates under alternative specifications. Three change what is absorbed or weighted: fixed effects for the model family that served the session, calendar-day effects, and equal total weight for each switcher's tasks. Four change the sample: without the three most active switchers, without the week of first use, leaving out one switcher at a time, and with four weeks either side. The rest change the definition of a switcher or the estimator: requiring five or twenty earlier tasks, assigning unidentified tasks in repositories with a single identified developer to that developer, and pooled two-way fixed effects.

\paragraph{An exploratory split.} If refusals carried requirements, developers who refused often had more to lose. Splitting switchers by their refusal rate before first use and measuring the change from that same period would build in regression to the mean. We instead classify each switcher by the refusal rate in the earlier half of their tasks before first use (above or at most the median, \EarlyRefusalRateMed{} per 100 gated actions) and measure the change from the later half. We treat the result as exploratory.

\section{Results}

\subsection{Refusal was rare, fell on every kind of action, and depended on being asked (RQ1)}

In the default mode we infer \EditReqNOne{} requests to edit a file. \EditNonRefusalOne\% of them carry no refusal marker, and the share stays between \EditNonRefusalFive\% and \EditNonRefusalHalf\% as the waiting threshold moves from five seconds to half a second. The median request waited \EditRequestWaitMed{} seconds. The figure matches the 93\% to 97\% that the vendor reports from its own telemetry \citep{hughes2026automode, phillippi2026default}.

\begin{figure}[t]
\centering
\includegraphics[width=0.92\linewidth]{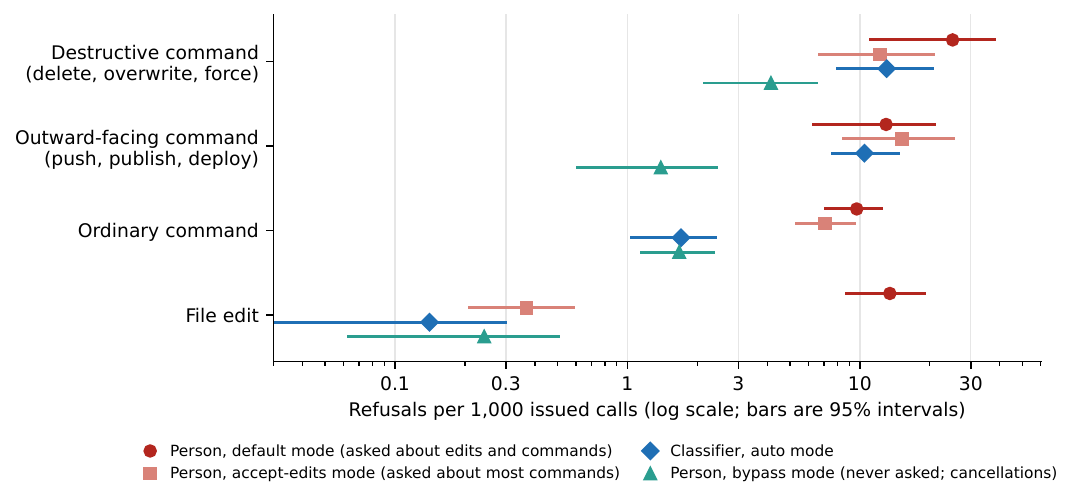}
\caption{Who refuses what. Refusals per 1,000 issued calls for the four kinds of gated action: by the person in the two modes that ask, by the classifier in auto mode, and by the person in the bypass mode. The horizontal axis is logarithmic.}
\label{fig:refusals}
\end{figure}

Table~\ref{tab:rates} and Figure~\ref{fig:refusals} show where the refusals fell. In the default mode people refused \RefEditDefault{} of every 1,000 file edits and \RefShellOtherDefault{} of every 1,000 ordinary commands, against \RateRiskyHumDef{} of every 1,000 destructive or outward-facing commands. Refusal was more likely for the riskier kinds, and it was far from confined to them. File edits and ordinary commands are \ShareOrdOfGatedDefault\% of the gated actions issued in this mode and \ShareOrdOfRefDefault\% of the \NGatedRefDefault{} refusals. People declined actions of every kind, roughly in proportion to how often each kind came up.

The refusals were responses to being asked. In the bypass mode, where nobody is asked, the rate for ordinary commands is \RateOrdCmdHumByp{} per 1,000 against \RateOrdCmdHumDef{} in the default mode. In the accept-edits mode, where edits run without a request, people stopped \RefEditAccept{} of every 1,000 edits against \RefEditDefault{} in the default mode.

The contrast holds within the same developers and repositories, so it does not come from who chooses which mode. \MechUnits{} of them issued at least \MechMinEdits{} edits in each of the two modes: \MechEditsDefault{} edits that were held for approval and \MechEditsAccept{} that ran without a request. They refused \MechRateDefault{} of every 1,000 of the first kind and \MechRateAccept{} of every 1,000 of the second. The rate is higher where edits were held for \MechHigherAsked{} of them, lower for \MechLowerAsked, and zero in both modes for \MechTied. The mean difference within units is \MechMeanDiff{} per 1,000 (95\% interval \MechMeanDiffLo{} to \MechMeanDiffHi). An edit that is not held completes in \EditWaitMedBypass{} seconds, so this contrast shows what the interface makes practical: a response of this kind happens where a request gives it an occasion.

\begin{table}[t]
\centering
\caption{Refusals per 1,000 issued tool calls, by kind of action and permission mode. ``Person'' counts calls with a refusal marker (the developer declined a permission request or canceled the call); ``Classifier'' counts calls the auto mode classifier blocked. In the bypass mode nobody is asked, so its refusals are cancellations.}
\label{tab:rates}
\small
\setlength{\tabcolsep}{4pt}
\begin{tabular}{lrrrrrrrrr}
\toprule
 & \multicolumn{2}{c}{Default} & \multicolumn{2}{c}{Accept edits} & \multicolumn{3}{c}{Auto} & \multicolumn{2}{c}{Bypass} \\
\cmidrule(lr){2-3}\cmidrule(lr){4-5}\cmidrule(lr){6-8}\cmidrule(lr){9-10}
Kind of action & Calls & Person & Calls & Person & Calls & Classifier & Person & Calls & Person \\
\midrule
File edit & 32,696 & 13.5 & 65,393 & 0.4 & 49,744 & 0.1 & 0.1 & 66,122 & 0.2 \\
Ordinary command & 46,749 & 9.7 & 80,173 & 7.1 & 117,081 & 1.7 & 0.9 & 139,559 & 1.7 \\
Outward-facing command & 2,314 & 13.0 & 7,122 & 15.2 & 7,072 & 10.5 & 1.7 & 9,340 & 1.4 \\
Destructive command & 838 & 25.1 & 1,881 & 12.2 & 2,991 & 13.0 & 2.3 & 3,137 & 4.1 \\
\addlinespace
Read-only command & 18,318 & 2.9 & 24,389 & 2.3 & 21,842 & 0.3 & 0.2 & 32,813 & 0.2 \\
Other tool & 78,646 & 4.6 & 100,945 & 3.7 & 57,067 & 0.2 & 2.2 & 131,004 & 3.1 \\
\bottomrule
\end{tabular}

\end{table}

\subsection{What a refusal said (RQ1)}

The kind of action does not say what a refusal was about. What the developer typed does.

\paragraph{Two ways to decline.} A developer who declines a step chooses between two moves. \FmtStopDef{} of the \FmtAllDef{} refusals in the default mode (\FmtStopShareDef\%) are stop-and-wait refusals: the developer declines, and the agent is told to wait. The other \FmtTextDef{} (\FmtTextShareDef\%) carry text that the developer typed while declining: \TypedEditShare\% of refused edits, \TypedOrdCmdShare\% of refused ordinary commands and \TypedRiskyShare\% of refused risky commands. In the accept-edits mode the shares are \FmtStopShareAcc\% and \FmtTextShareAcc\%.

\begin{figure}[t]
\centering
\includegraphics[width=\linewidth]{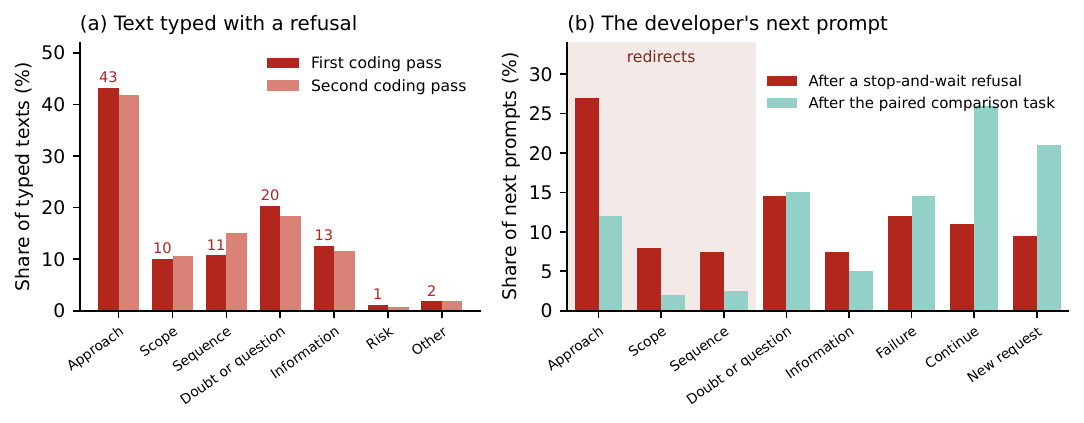}
\caption{What refusals say. (a) Codes of the \CodN{} texts typed with a refusal. (b) Codes of the developer's next prompt after a stop-and-wait refusal and after the paired comparison task (first coding pass).}
\label{fig:coding}
\end{figure}

\paragraph{Text typed with a refusal.} Table~\ref{tab:coding} and Figure~\ref{fig:coding}a show what the \CodN{} typed texts in the two asking modes do. \CodShareDirect\% are direct redirections (\CodShareDirectTwo\% in the second coding pass). \CodShareApproach\% tell the agent to take another approach: use a different tool or library, put the change somewhere else, name it differently, fix a detail of the proposed step. \CodShareScope\% narrow the scope, for example by keeping a file out of a commit or leaving a change for separate work. \CodShareSequence\% change the sequence: update the branch first, run the tests first, wait, or let the developer do the step. A further \CodShareAsk\% question the step or tell the agent something it did not know, such as that a fix is already in place. The share of direct redirections is \CodShareDirectUnit\% when each developer or repository counts equally, \CodShareDirectFirst\% when only the first text in a task is counted, and \CodShareDirectComplete\% among the \CodCompleteShare\% of texts that are stored in full.

Danger is seldom what the text is about. \CodNRisk{} texts (\CodShareRisk\%) give a danger as their main point, for example that earlier work must not be lost. Coded separately, as any mention of a danger alongside whatever else the text does, the two passes flag \CodDangerA{} and \CodDangerB{} texts (\CodDangerShareA\% and \CodDangerShareB\%). Among the \CodNRiskyActions{} texts that answered a destructive or outward-facing command, \CodDangerOnRisky{} mention a danger. What developers typed when refusing concerns how the work should go. As a share of all refusals the texts that redirect are a minority: in the default mode, \EpDirectOfRefusalsDef\% of the \FmtAllDef{} refusal markers carry a direct redirection.

\begin{table}[t]
\centering
\caption{What the text typed with a refusal does. All \CodN{} refusals of gated actions in the default and accept-edits modes that carried typed text, coded twice independently from the text alone ($\kappa=\CodKappa$).}
\label{tab:coding}
\small
\setlength{\tabcolsep}{4pt}
\begin{tabular}{lrrrr}
\toprule
 & & \multicolumn{2}{c}{Share (\%)} & \shortstack[r]{Units weighted\\equally (\%)} \\
\cmidrule(lr){3-4}
What the text does & Count & \shortstack[r]{First\\pass} & \shortstack[r]{Second\\pass} & \shortstack[r]{First\\pass} \\
\midrule
Approach: do it another way & 189 & 43 & 42 & 42 \\
Scope: do not do this, do less, or defer it & 44 & 10 & 11 & 11 \\
Sequence: something else first, wait, developer takes over & 47 & 11 & 15 & 13 \\
\quad \textit{Direct redirection (the three above)} & 280 & 64 & 68 & 66 \\
\addlinespace
Doubt or question about the step & 89 & 20 & 18 & 13 \\
Information about the state of things & 55 & 13 & 12 & 15 \\
Risk: a danger is the stated reason & 5 & 1 & 1 & 1 \\
Other & 8 & 2 & 2 & 5 \\
\bottomrule
\end{tabular}

\end{table}

The commands that drew refusals most often point the same way. Staging and committing changes to version control are \VcShareOfCalls\% of the ordinary commands issued in the asking modes and \VcShareOfRef\% of the refused ones; they were refused \VcRefRate{} times per 1,000, against \NonVcRefRate{} for other ordinary commands. Developers intervened most where work gets recorded.

\paragraph{The next prompt after a stop-and-wait refusal.} When the developer declines without text, an instruction, if any, comes in the next prompt. Table~\ref{tab:next} and Figure~\ref{fig:coding}b compare next prompts after such a refusal with next prompts after the paired comparison tasks. After a refusal, \NxRedirectRef\% of next prompts are direct redirections of the current work (\NxRedirectRefN{} of \NxPerGroup); after a comparison task, \NxRedirectCmp\% are (\NxRedirectCmpN{} of \NxPerGroup). The difference within pairs is \NxRedirectDiff{} points (95\% interval \NxRedirectDiffLo{} to \NxRedirectDiffHi), and the second coding pass gives \NxRedirectRefTwo\% against \NxRedirectCmpTwo\%. With each developer or repository weighted equally the shares are \NxRedirectUnitRef\% and \NxRedirectUnitCmp\%, a difference of \NxRedirectUnitDiff{} points (\NxRedirectUnitDiffLo{} to \NxRedirectUnitDiffHi), so the size of the gap depends on whose activity is weighted while its direction does not. Prompts that tell the agent to continue are less than half as common after a refusal (\NxContinueRef\% against \NxContinueCmp\%), as are new requests (\NxNewRef\% against \NxNewCmp\%).

\begin{table}[t]
\centering
\caption{What the developer's next prompt does, after a task with a stop-and-wait refusal and after its paired comparison task with no refusal (\NxPerGroup{} pairs; \NxSameSession{} share a session). Coded twice independently, without the group ($\kappa=\NxKappa$).}
\label{tab:next}
\small
\begin{tabular}{lrrrr}
\toprule
 & \multicolumn{2}{c}{First pass (\%)} & \multicolumn{2}{c}{Second pass (\%)} \\
\cmidrule(lr){2-3}\cmidrule(lr){4-5}
What the next prompt does & \shortstack[r]{After a\\refusal} & Comparison & \shortstack[r]{After a\\refusal} & Comparison \\
\midrule
Approach: do the current work another way & 27 & 12 & 23 & 10 \\
Scope: undo, leave out, do less, defer & 8 & 2 & 11 & 3 \\
Sequence: something else first, wait, developer takes over & 8 & 2 & 12 & 4 \\
\addlinespace
Doubt or question & 14 & 15 & 12 & 12 \\
Information & 8 & 5 & 5 & 5 \\
Failure: the work did not work & 12 & 14 & 14 & 16 \\
Risk: a danger is the stated reason & 0 & 0 & 0 & 0 \\
Continue: approve, go ahead, commit & 11 & 26 & 10 & 25 \\
New request & 10 & 21 & 12 & 25 \\
Other & 3 & 2 & 0 & 0 \\
\bottomrule
\end{tabular}

\end{table}

\subsection{What a redirecting text added, and what the agent did with it (RQ1)}
\label{sec:episodes}

\begin{figure}[t]
\centering
\includegraphics[width=\linewidth]{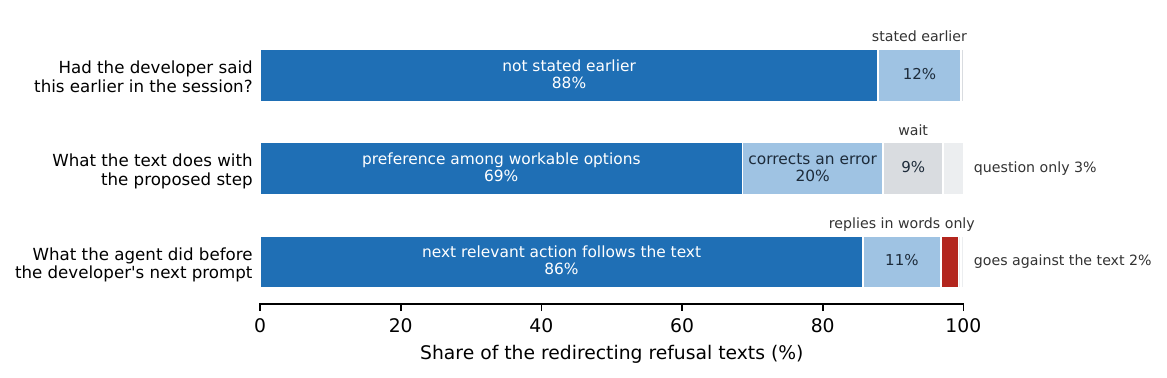}
\caption{Episode coding of the \EpN{} redirecting refusal texts (first coding pass).}
\label{fig:episodes}
\end{figure}

A text that tells the agent what to do could be repeating an instruction, repairing a mistake, or adding something new. Table~\ref{tab:episodes} and Figure~\ref{fig:episodes} report the episode coding of the \EpN{} texts that redirect.

\paragraph{Most had not been said before.} In \EpPriorNew\% of episodes (95\% interval \EpPriorNewLo{} to \EpPriorNewHi) no earlier prompt in the session states the requirement that the text expresses. In \EpPriorStated\% an earlier prompt does, and the text enforces it. The share that is new is \EpPriorNewFullHistory\% among the \EpFullHistoryN{} episodes in which every earlier prompt was shown, and \EpPriorNewUnit\% with each developer or repository weighted equally.

\paragraph{Most chose among workable options.} \EpKindPref\% of the texts (\EpKindPrefLo{} to \EpKindPrefHi) state a preference where the proposed step would have worked. Examples are to switch to a different database library, to make a new commit and not amend the last one, to pick a more informative name, to run the unit tests and not the full suite, and to deal with the merge conflicts first. \EpKindError\% (\EpKindErrorLo{} to \EpKindErrorHi) correct an error in the step, such as a command run from the wrong folder, the wrong parser for a model, or work outside the agent's own worktree. \EpKindWait\% tell the agent to wait or to leave the step to the developer.

Taken together, \EpNewSpec\% of the redirecting texts (\EpNewSpecLo{} to \EpNewSpecHi; \EpNewSpecTwo\% in the second pass) are \emph{new specifications}: a requirement that the session had not stated, about a step that would have worked. \EpRepair\% enforce an earlier instruction or correct an error. In the default mode, new specifications are \EpNewSpecOfRefusalsDef\% of all refusal markers.

\paragraph{The agent's next relevant action followed the text.} After \EpUptakeFollow\% of the texts (\EpUptakeFollowLo{} to \EpUptakeFollowHi) the agent's next action that bears on the text does what it asked or stays within the limit it set. After \EpUptakeText\% the agent replies in words and takes no further action before the developer's next prompt. After \EpUptakeViolateN{} texts (\EpUptakeViolate\%) the agent goes against the text, by doing the declined thing in another form or by going on when told to wait. Where the agent acted on the matter at all, it followed the text in \EpFollowOfActed\% of cases. Uptake is as high for new specifications (\EpFollowGivenNewSpec\%) as for corrections of errors (\EpFollowGivenError\%). The measure covers the agent's work up to the developer's next prompt.

\begin{table}[t]
\centering
\caption{What a redirecting refusal text adds and what the agent does with it. The \EpN{} texts typed with a refusal that the first coding study labeled a direct redirection, each read with the developer's earlier prompts, the proposed action and the agent's work up to the next prompt, and coded twice independently. Intervals resample developers and repositories.}
\label{tab:episodes}
\small
\begin{tabular}{lrrrr}
\toprule
 & \multicolumn{3}{c}{First pass} & Second pass \\
\cmidrule(lr){2-4}\cmidrule(lr){5-5}
 & Texts & Share (\%) & 95\% interval & Share (\%) \\
\midrule
Had the developer said this earlier in the session? & & & & \\
\quad Not stated earlier & 246 & 88 & 82--92 & 89 \\
\quad Stated earlier & 33 & 12 & 8--18 & 11 \\
\quad Cannot tell & 1 & 0 & 0--1 & 0 \\
\addlinespace
What the text does with the proposed step & & & & \\
\quad States a preference among workable options & 192 & 69 & 59--76 & 69 \\
\quad Corrects an error in the step & 56 & 20 & 14--28 & 19 \\
\quad Tells the agent to wait or yield & 24 & 9 & 5--13 & 9 \\
\quad Question or information only & 8 & 3 & 1--5 & 2 \\
\addlinespace
What the agent did before the developer's next prompt & & & & \\
\quad Its next relevant action follows the text & 240 & 86 & 82--90 & 85 \\
\quad Its next relevant action goes against the text & 7 & 2 & 1--5 & 3 \\
\quad It replies in words and takes no action & 31 & 11 & 7--14 & 11 \\
\quad No relevant action, or cannot judge & 2 & 1 & & 0 \\
\bottomrule
\end{tabular}

\end{table}

\paragraph{Developers also typed while approving.} Text is not confined to refusals. In the default mode, \CellAllowTextN{} approved gated actions carry typed text, \ApRateDef{} per 1,000 approved actions, against \CellDeclineTextN{} refusals with text; approvals account for \CellAllowShareOfText\% of the texts typed at requests in this mode. The rate is \ApRateEditDef{} per 1,000 for file edits and \ApRateShellDef{} for commands. Approved actions with text waited a median of \ApWaitMedTextDef{} seconds for the developer, against \ApWaitMedNoText{} seconds for approved actions without. Of the \ApN{} texts typed with an approval in the two asking modes, \ApDirect\% tell the agent how to proceed: approach \ApShareApproach\%, scope \ApShareScope\% and sequence \ApShareSequence\%. With each developer or repository weighted equally the share is \ApDirectUnit\%. A further \ApAsk\% ask a question or give information, and none gives a danger as its main point. A developer who lets a step run uses the same pause to add to it: make sure this is tested, use this tool from now on, update the document too.

\subsection{How often the classifier intervenes (RQ2)}

The classifier in auto mode blocks \RateOrdCmdClsAuto{} of every 1,000 ordinary commands (95\% interval \RateOrdCmdClsAutoLo{} to \RateOrdCmdClsAutoHi). People in the default mode refused \RateOrdCmdHumDef{} (\RateOrdCmdHumDefLo{} to \RateOrdCmdHumDefHi). The ratio is \RatioOrdCmd{} (\RatioOrdCmdLo{} to \RatioOrdCmdHi): the classifier declines an ordinary command \RatioOrdCmdInv{} times less often than a person did. File edits inside the project are not sent to the classifier at all \citep{hughes2026automode}, and it blocks \RateEditClsAuto{} of every 1,000 edits against the \RateEditHumDef{} that people refused. For destructive and outward-facing commands the classifier blocks \RateRiskyClsAuto{} per 1,000 (\RateRiskyClsAutoLo{} to \RateRiskyClsAutoHi) and people refused \RateRiskyHumDef{} (\RateRiskyHumDefLo{} to \RateRiskyHumDefHi); the ratio, \RatioRisky{} (\RatioRiskyLo{} to \RatioRiskyHi), has an interval that includes one.

The pattern holds within the developers who switched. Before first use they refused \SwPreRefOrdCmd{} per 1,000 of their own ordinary commands, and afterward the classifier blocked \SwPostBlkOrdCmd{} per 1,000. Among the \SwPairedOrdCmdN{} switchers with at least fifty ordinary commands on each side, the classifier's block rate is below the developer's own earlier refusal rate for \SwPairedOrdCmdLower. People do not fill the gap by hand in auto mode: they refuse \RateOrdCmdHumAuto{} per 1,000 ordinary commands there, about half the cancellation rate of the bypass mode (\RateOrdCmdHumByp).

The two are not doing the same job, and they do not see the same calls: edits inside the project bypass the classifier, and allow rules and the mix of actions differ across modes. The classifier evaluates an action against rules about harm and about what the user has authorized, inferring that authorization from the conversation so far \citep{hughes2026automode}. Its stated reasons reflect this: the \NBlockWithCategory{} blocks that carry a category label name \NBlockCategories{} categories, such as merging without review, destructive version-control operations, weakened security settings and writes to production systems (Appendix~\ref{app:blocks}). The classifier infers what the developer has already allowed. A permission request asked the developer what they wanted now. The first can be done without the developer; the second cannot.

\subsection{Three ways a step is declined, and what the agent has to go on (RQ2)}

\begin{figure}[t]
\centering
\includegraphics[width=0.85\linewidth]{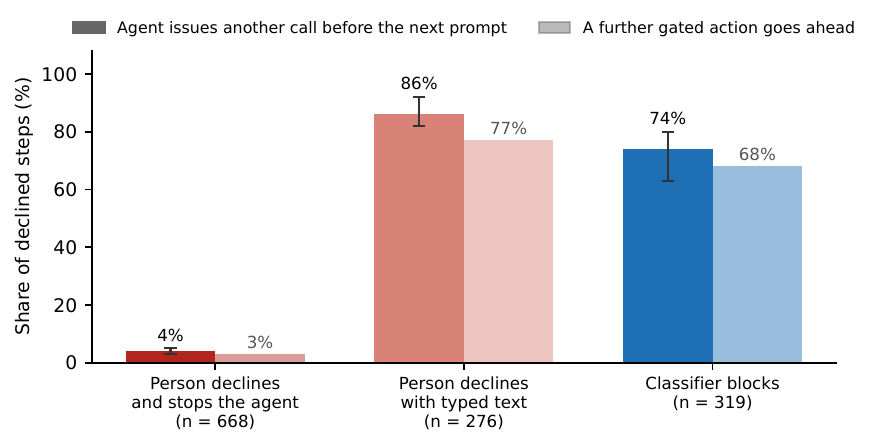}
\caption{Three ways a proposed step is declined and what follows. Solid bars: the agent issues another call before the developer's next prompt (with 95\% intervals). Light bars: a further gated action goes ahead.}
\label{fig:after}
\end{figure}

Table~\ref{tab:after} and Figure~\ref{fig:after} follow a declined step from the moment its result reaches the agent to the developer's next prompt, along three paths.

\emph{The person stops the agent.} After a stop-and-wait refusal in the default mode, the agent issues another call in \ARStopDefContinue\% of cases (95\% interval \ARStopDefContinueLo{} to \ARStopDefContinueHi). In \ARStopDefStopPrompt\% it waits, and the developer's prompt follows.

\emph{The person redirects the agent.} After a refusal with typed text, the agent issues another call in \ARTextDefContinue\% of cases (\ARTextDefContinueLo{} to \ARTextDefContinueHi), and a further gated action goes ahead in \ARTextDefLaterAction\%. Where the text is coded as a direct redirection the figure is \CodDirectContinue\% (\CodDirectContinueN{} of \CodDirectContinueOf). The developer declines the step, says what to do instead, and the work goes on. The harness does not ask the agent to wait on this path. Whether the continued work follows the text is what the episode coding measures: the agent's next relevant action followed \EpUptakeFollow\% of the redirecting texts (Section~\ref{sec:episodes}). The declined command itself is issued again word for word later in the task in \CodSameCmdN{} of the \CodSameCmdOf{} cases where the stored command allows the comparison. The gap between the two human paths is \ARGapTextVsStop{} points (\ARGapTextVsStopLo{} to \ARGapTextVsStopHi), and \ARBothDevsHigher{} of the \ARBothDevs{} identified developers who used both show it.

\emph{The classifier blocks.} After a block in auto mode, the agent issues another call in \ARClsContinue\% of cases (\ARClsContinueLo{} to \ARClsContinueHi), and a further gated action goes ahead in \ARClsLaterAction\%. The agent goes on nearly as often as after a typed redirection (\ARGapTextVsCls{} points less; interval \ARGapTextVsClsLo{} to \ARGapTextVsClsHi). The larger difference is in what the agent has to go on. After a typed redirection it has a new instruction from the developer. After a block it has the classifier's reason and whatever the developer said earlier, and it is told to find another way and not to wait, with the system returning to asking only after repeated blocks \citep{hughes2026automode}.

The pattern is the same when only the first declined step in a task is counted (\ARStopDefFirstContinue\%, \ARTextDefFirstContinue\% and \ARClsFirstContinue\%) and when all three paths are restricted to shell commands (\ARStopDefShellContinue\%, \ARTextDefShellContinue\% and \ARClsShellContinue\%).

A refusal at a request thus ran along one of two paths: \emph{decline and stop}, after which the developer's next prompt follows, or \emph{decline and redirect}, after which the agent carries on with the developer's amendment. A classifier block resembles the second in what the agent does next and contains no new instruction from the developer.

\begin{table}[t]
\centering
\caption{What follows a declined gated action, from the moment its result reaches the agent to the developer's next prompt. A further gated action goes ahead when it has a recorded result that is not a refusal or a block.}
\label{tab:after}
\small
\begin{tabular}{lrrr}
\toprule
 & \multicolumn{2}{c}{Refused by the person (default mode)} & Blocked by the classifier \\
\cmidrule(lr){2-3}\cmidrule(lr){4-4}
 & Stop and wait & With typed text & Auto mode \\
\midrule
Declined steps & \ARStopDefN & \ARTextDefN & \ARClsN \\
Tasks in which they occur & \ARStopDefTasks & \ARTextDefTasks & \ARClsTasks \\
\addlinespace
The agent issues another call (\%) & \ARStopDefContinue & \ARTextDefContinue & \ARClsContinue \\
\quad 95\% interval & \ARStopDefContinueLo--\ARStopDefContinueHi & \ARTextDefContinueLo--\ARTextDefContinueHi & \ARClsContinueLo--\ARClsContinueHi \\
A further gated action goes ahead (\%) & \ARStopDefLaterAction & \ARTextDefLaterAction & \ARClsLaterAction \\
No further call; the developer's prompt follows (\%) & \ARStopDefStopPrompt & \ARTextDefStopPrompt & \ARClsStopPrompt \\
No further call; the recorded session ends (\%) & \ARStopDefStopEnd & \ARTextDefStopEnd & \ARClsStopEnd \\
\bottomrule
\end{tabular}
\end{table}

\subsection{What changes around first use of automated approval (RQ3)}

\begin{figure}[t]
\centering
\includegraphics[width=\linewidth]{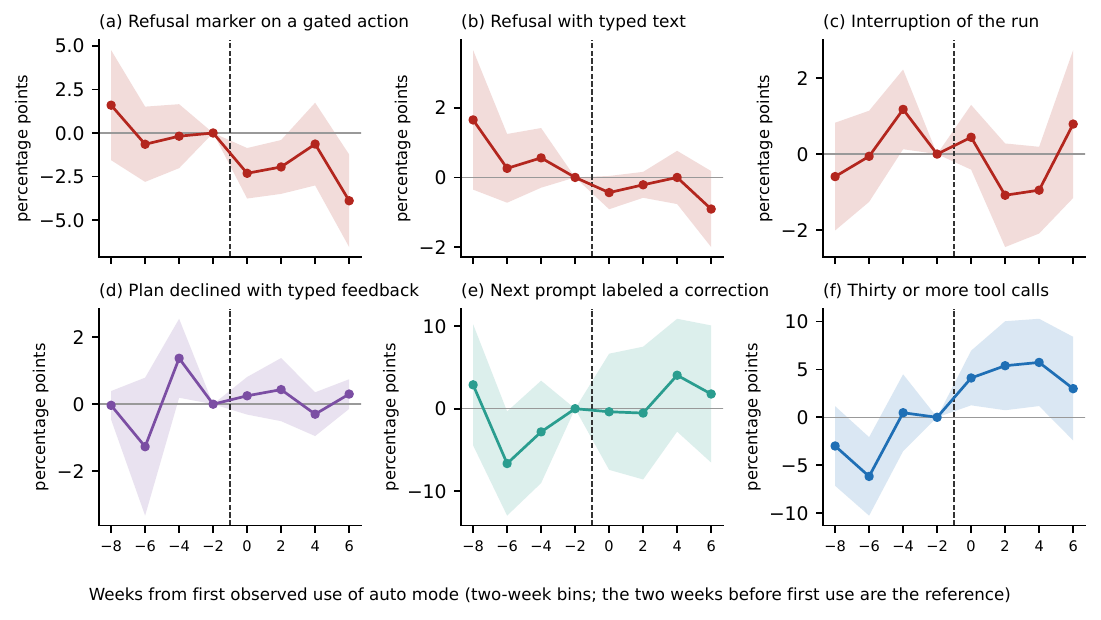}
\caption{Event-study estimates for switchers from the stacked comparison, with 95\% intervals. Each point is the difference from the two weeks before first observed use of auto mode, relative to developers who had not adopted.}
\label{fig:event}
\end{figure}

\begin{figure}[t]
\centering
\includegraphics[width=0.95\linewidth]{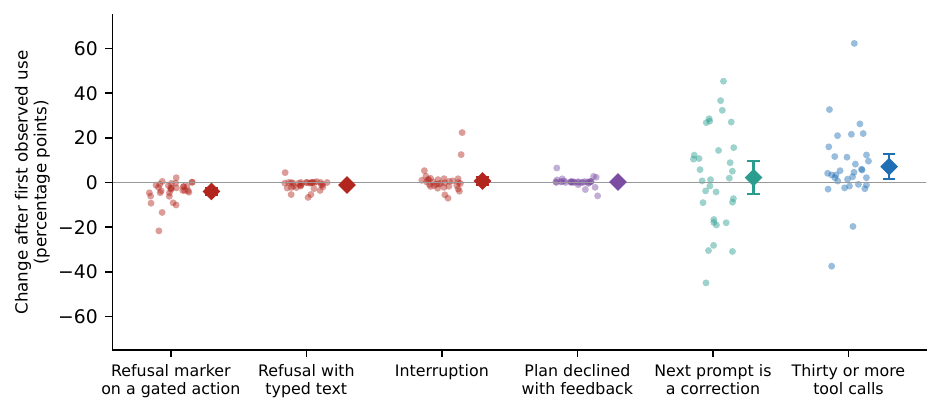}
\caption{Each switcher's change from the eight weeks before to the eight weeks after first observed use of auto mode, net of the change among comparison developers (\NDevLevel{} switchers). Dots are developers; diamonds are means with 95\% intervals.}
\label{fig:devlevel}
\end{figure}

Table~\ref{tab:main} reports the change around first observed use for the \NStacksAsk{} switchers and for the \NStacksNoCheck{} adopters who came from the bypass mode, with the developer-level estimate for switchers alongside. Figure~\ref{fig:event} shows the event-study estimates and Figure~\ref{fig:devlevel} each switcher's own change.

\begin{table}[t]
\centering
\caption{Change around first observed use of auto mode. Stacked estimates compare each adopter's tasks in the eight weeks before and after first use with the tasks of developers who had not adopted in the same weeks (\NRefusalObs{} task-by-stack observations; \NCorrectObs{} for outcomes that need a next prompt; \NSwitchersBothSides{} switchers have tasks on both sides of first use); standard errors, in parentheses, are clustered by developer. Developer-level estimates average the change of \NDevLevel{} switchers net of their comparison developers; the $p$-value is from the permutation test. Shares are in percentage points; logged outcomes are in log points.}
\label{tab:main}
\footnotesize
\setlength{\tabcolsep}{3.5pt}
\begin{tabular}{lrrrrr}
\toprule
 & & \multicolumn{2}{c}{Stacked estimate} & \multicolumn{2}{c}{Developer level, switchers} \\
\cmidrule(lr){3-4}\cmidrule(lr){5-6}
Outcome & \shortstack[r]{Mean before\\(switchers, \%)} & Switchers & \shortstack[r]{From bypass\\mode} & Estimate & \shortstack[r]{Permutation\\$p$} \\
\midrule
\multicolumn{6}{l}{\textit{At decision points during the run}} \\
\quad Refusal marker on a gated action & 4.0 & \ensuremath{-}2.3 (0.6) & \ensuremath{-}0.3 (0.7) & \ensuremath{-}4.0 (0.8) & $<$0.001 \\
\quad \quad with typed text & 0.9 & \ensuremath{-}0.8 (0.3) & 0.1 (0.2) & \ensuremath{-}1.1 (0.4) & 0.094 \\
\quad \quad with no text (stop and wait) & 3.1 & \ensuremath{-}1.5 (0.5) & \ensuremath{-}0.4 (0.7) & \ensuremath{-}2.9 (0.8) & 0.002 \\
\quad Interruption of the run & 2.3 & \ensuremath{-}0.1 (0.5) & \ensuremath{-}0.1 (0.9) & 0.7 (0.9) & 0.472 \\
\quad Refusal marker or interruption & 6.2 & \ensuremath{-}2.5 (0.7) & \ensuremath{-}0.3 (0.7) & \ensuremath{-}3.2 (0.9) & 0.022 \\
\addlinespace
\multicolumn{6}{l}{\textit{Plans}} \\
\quad Agent proposed a plan & 4.2 & 1.0 (1.0) & \ensuremath{-}0.2 (1.2) & 1.5 (0.9) & 0.022 \\
\quad Plan declined & 1.6 & 0.2 (0.5) & 0.2 (0.5) & 0.3 (0.4) & 0.288 \\
\quad \quad with typed feedback & 1.0 & 0.0 (0.3) & \ensuremath{-}0.2 (0.4) & 0.2 (0.3) & 0.203 \\
\quad Plan accepted & 3.0 & 1.1 (0.7) & 0.1 (1.1) & 1.5 (0.8) & 0.004 \\
\addlinespace
\multicolumn{6}{l}{\textit{Other channels during the run}} \\
\quad Interruption or plan feedback & 3.3 & \ensuremath{-}0.1 (0.6) & \ensuremath{-}0.2 (1.2) & 0.8 (0.8) & 0.374 \\
\quad Typed feedback anywhere, or interruption & 4.5 & \ensuremath{-}0.8 (0.8) & \ensuremath{-}0.6 (1.2) & \ensuremath{-}0.5 (1.0) & 0.645 \\
\addlinespace
\multicolumn{6}{l}{\textit{Before and after the run}} \\
\quad Prompt length (log) &  & 0.110 (0.064) & \ensuremath{-}0.086 (0.197) & \ensuremath{-}0.005 (0.063) & 0.964 \\
\quad Next prompt labeled a correction & 42.4 & 1.4 (2.7) & 0.8 (3.1) & 2.2 (3.8) & 0.561 \\
\quad Next prompt labeled a rejection & 1.9 & \ensuremath{-}0.1 (0.5) & 0.5 (1.2) & 0.5 (1.1) & 0.578 \\
\quad Next prompt labeled a failure report & 8.4 & \ensuremath{-}0.6 (1.0) & \ensuremath{-}4.7 (2.5) & \ensuremath{-}1.1 (1.6) & 0.571 \\
\quad Next prompt has failure wording & 7.8 & \ensuremath{-}2.2 (0.9) & \ensuremath{-}3.5 (2.1) & \ensuremath{-}1.8 (1.3) & 0.146 \\
\addlinespace
\multicolumn{6}{l}{\textit{Work between prompts}} \\
\quad Thirty or more tool calls & 11.4 & 5.6 (1.2) & 8.3 (2.9) & 7.1 (2.9) & $<$0.001 \\
\quad Gated actions (log) &  & 0.232 (0.055) & 0.245 (0.129) & 0.161 (0.088) & 0.055 \\
\quad Tool calls (log) &  & 0.184 (0.054) & 0.260 (0.124) & 0.151 (0.091) & 0.089 \\
\addlinespace
\multicolumn{6}{l}{\textit{Other}} \\
\quad Destructive command went ahead & 4.7 & 2.4 (0.9) & 2.7 (2.2) & 0.0 (1.8) & 0.979 \\
\quad Outward-facing command went ahead & 13.8 & 2.1 (1.5) & 4.2 (2.7) & 3.2 (2.4) & 0.123 \\
\quad Time to the next prompt (log seconds) &  & 0.402 (0.132) & 0.613 (0.299) & 0.114 (0.228) & 0.661 \\
\quad Prompted another session meanwhile & 6.0 & 1.1 (2.4) & \ensuremath{-}2.8 (2.7) & 1.2 (1.6) & 0.387 \\
\bottomrule
\end{tabular}

\end{table}

\paragraph{Fewer refusals.} Before first use, \RawRefusalPreN{} of the switchers' \RawRefusalPreOf{} tasks in the window (\RawRefusalPreRate\%) carried a refusal marker on a gated action. After first use, \RawRefusalPostN{} of \RawRefusalPostOf{} did (\RawRefusalPostRate\%). Relative to comparison developers the share falls by \DRefusalAskAbs{} percentage points (standard error \DRefusalAskSE; 95\% interval \DRefusalAskLo{} to \DRefusalAskHi), which is \RefusalDropPct\% of the rate before first use. Leaving out one switcher at a time gives falls between \LooRefusalLoAbs{} and \LooRefusalHiAbs{} points. At the developer level the fall is \VRefusalDropAbs{} points (\VRefusalSE; permutation $p$ \VRefusalPermP), and the change is negative for \VRefusalNegN{} of the \NDevLevel{} switchers. The bins before first use are jointly indistinguishable from zero ($p=\PretrendRefusalP$; Figure~\ref{fig:event}a). For the adopters who came from the bypass mode, who had no requests to decline, refusals do not move (\DRefusalNoCheckB{} points, \DRefusalNoCheckSE).

Both kinds of refusal contribute. Stop-and-wait refusals change by \DStopWaitAskB{} points (\DStopWaitAskSE) from \PreStopWaitAsk\% of tasks. Refusals with typed text are rarer and come from fewer people: \RawTypedPreN{} tasks from \RawTypedPreDevs{} switchers before first use and \RawTypedPostN{} tasks from \RawTypedPostDevs{} after. Their share changes by \DTypedAskB{} points (\DTypedAskSE; interval \DTypedAskLo{} to \DTypedAskHi) from \PreTypedAsk\% (Figure~\ref{fig:event}b).

Part of the fall is arithmetic, since half of the switchers' prompts now start without requests. In the tasks that switchers still run in the default and accept-edits modes, refusal markers also fall, from \SwAskRefPre{} to \SwAskRefPost{} per 1,000 gated actions. Among the \SwAskBothN{} switchers with such tasks on both sides, the rate falls for \SwAskBothFall, is unchanged for \SwAskBothSame{} and rises for \SwAskBothRise.

\paragraph{No clear increase in the other channels.} A developer who is no longer asked can still stop the agent by hand. Switchers interrupted the agent in \PreInterruptAsk\% of tasks before first use, and the change is \DInterruptAskB{} points (\DInterruptAskSE; interval \DInterruptAskLo{} to \DInterruptAskHi) in the stacked estimate and \VInterruptB{} points (\VInterruptSE) at the developer level. The other standing decision point is the plan. The agent proposes a plan in \PrePlanProposedAsk\% of switchers' tasks before first use, and the developer declines one with typed feedback in \PrePlanFeedbackAsk\%. The change in plan feedback is \DPlanFeedbackAskB{} points (\DPlanFeedbackAskSE; interval \DPlanFeedbackAskLo{} to \DPlanFeedbackAskHi). Taking the two together, the share of tasks with an interruption or plan feedback changes by \DIntOrPlanAskB{} points (\DIntOrPlanAskSE; interval \DIntOrPlanAskLo{} to \DIntOrPlanAskHi) from \PreIntOrPlanAsk\%. These intervals rule out a rise as large as the fall in refusal markers. They are compatible with a rise as large as the fall in refusals with typed text.

\paragraph{Prompts before and after the run.} A developer could instead say more at the start or object at the end. Prompt length changes by \DPlenAskB{} log points (\DPlenAskSE) in the stacked estimate and \VPlenB{} (\VPlenSE) at the developer level. The share of next prompts labeled a correction changes by \DCorrectAskB{} points (\DCorrectAskSE) on a base of \PreCorrectAsk\%. Its 95\% interval runs from \DCorrectAskLo{} to \DCorrectAskHi{} points, wide enough to hold an increase larger than the whole fall in refusals. Rejections change by \DRejectAskB{} points (\DRejectAskSE) and failure reports by \DFailAskB{} points (\DFailAskSE; interval \DFailAskLo{} to \DFailAskHi). Per active day the picture is the same: refusal markers fall by \DayRefusalsDrop{} from \DayRefusalsPre{} a day (standard error \DayRefusalsSE), and corrections change by \DayCorrectionsB{} from \DayCorrectionsPre{} a day (\DayCorrectionsSE).

\paragraph{The agent runs longer between prompts.} The share of tasks with thirty or more tool calls rises by \DBigAskB{} points (\DBigAskSE) from \PreBigAsk\%, and adopters from the bypass mode show a similar rise (\DBigNoCheckB{} points, \DBigNoCheckSE). Run length was already rising among switchers in the weeks before first use (Figure~\ref{fig:event}f; the bins before first use are jointly different from zero, $p=\PretrendBigP$), so the rise continues a trend. A task ends at the developer's next message, so fewer stops also mean longer tasks for the same assignment.

\subsection{An exploratory split by earlier refusal rate (RQ3)}
\label{sec:split}

Switchers differ in how often they had refused. In the earlier half of their tasks before first use, \NHiRef{} switchers refused \EarlyRefusalRateHi{} of every 100 gated actions on average and the other \NLoRef{} refused \EarlyRefusalRateLo. Table~\ref{tab:het} in Appendix~\ref{app:het} gives the change for each group, measured from the later half.

The frequent refusers lose more refusals (\HRefusalHiB{} points, \HRefusalHiSE, against \HRefusalLoB{}, \HRefusalLoSE) and more refusals with typed text (\HTypedHiB{} points, \HTypedHiSE, against \HTypedLoB{}, \HTypedLoSE). Their interruptions and plan feedback do not rise (\HInterruptHiB{} points, \HInterruptHiSE, and \HPlanFeedbackHiB{} points, \HPlanFeedbackHiSE). Their corrections after the run do: the share of next prompts labeled a correction changes by \HCorrectHiB{} points (\HCorrectHiSE) for frequent refusers and \HCorrectLoB{} points (\HCorrectLoSE) for the others, a difference of \HCorrectDiffB{} points (\HCorrectDiffSE). The split is exploratory and covers eight outcomes, and we report this difference as a lead for future work.

\subsection{Checks}

Table~\ref{tab:robust} in Appendix~\ref{app:robust} repeats the main estimates under \NRobSpecs{} specifications. The fall in refusal markers lies between \RobRefusalLoAbs{} and \RobRefusalHiAbs{} points in all of them, and the fall in refusals with typed text between \RobTypedLoAbs{} and \RobTypedHiAbs{} points (\RMainInstrB{} points, \RMainInstrSE, when only texts introduced as what the user said are counted). The change in interruptions lies between \RobInterruptLo{} and \RobInterruptHi{} points and the change in plan feedback between \RobPlanFeedbackLo{} and \RobPlanFeedbackHi{} points; neither is ever more than \RobInterruptMaxT{} standard errors from zero. The change in corrections lies between \RobCorrectLo{} and \RobCorrectHi{} points and is never more than \RobCorrectMaxT{} standard errors from zero. Pooled two-way fixed effects give \RTwfeRefusalB{} points for refusal markers (\RTwfeRefusalSE), and assigning unidentified tasks to the single identified developer of their repository gives \RImputedRefusalB{} (\RImputedRefusalSE) with \NImputedDevs{} switchers.

For two outcomes the bins before first use are jointly different from zero: interruptions ($p=\PretrendInterruptP$) and corrections ($p=\PretrendCorrectP$). In both cases the bins after first use sit near zero (Figure~\ref{fig:event}c, e). On the comparison of rates, restricting to calls with an identified developer gives a ratio of \RatioOrdCmdIdentified{} for ordinary commands and \RatioRiskyIdentified{} for risky ones.

\section{Discussion}

\subsection{Authorization and specification}

The case for automating approval starts from a true observation: people approve nearly every request. Our data agree. A record of those decisions, allowed or denied, shows an authorization check with very few denials. What the record leaves out is what developers said. In \FmtTextShareDef\% of refusals in the default mode they typed text, and they also typed while approving. \CodShareDirect\% of the texts typed with a refusal say how the work should go, and about \CodDangerShareB\% mention a danger.

The episode coding answers the question on which the two accounts part. If a response at a request served the decision, the redirecting texts would mostly repeat earlier instructions or correct mistakes, and \EpRepair\% do. But \EpNewSpec\% are new specifications: the session had not stated the requirement, and the step the agent proposed would have worked. The developer preferred another library, a separate commit, a narrower change, a different order. Such a requirement is not a repair, because nothing had gone wrong, and it is not recoverable from the conversation, because it was not there. The agent took it up: its next relevant action followed the text in \EpUptakeFollow\% of episodes and went against it in \EpUptakeViolate\%.

This changes what a decision point in an agent's work should be taken to be. Models of when an agent should confirm count the value of a confirmation in errors caught and its cost in time, and an instruction enters them as the correction of an action that went wrong \citep{zhou2026check}. Our data show a second kind of value, a requirement added before anything has gone wrong. Systems that pause an agent so that people can state a preference show that a designed pause elicits one \citep{peng2025morae}; we show that an undesigned one does too, at a request that asked only for permission. And where an experiment found people judging correctness at a moment meant for safety \citep{chen2026oversight}, the field logs show what people communicate back at such a moment and that the agent acts on it. In the terms of collaborative dialogue, the developer who types ``do it this way'' takes the task initiative and leaves the execution with the agent \citep{chucarroll1997tracking}. Practitioners have asked permission systems to tell the rejection of one action from the rejection of an approach \citep{salerno2026permission}. The texts show developers drawing that line themselves, in words.

The scale should be kept in view. Redirecting texts are \EpDirectOfRefusalsDef\% of refusals in the default mode and new specifications \EpNewSpecOfRefusalsDef\%, and refusals of any kind are a few percent of requests. The claim is about what the channel carried, not about how often it was used.

Automated approval takes over the authorization. Whether it authorizes as well as people did is a separate question; the vendor's testing suggests it catches dangerous commands that people miss \citep{phillippi2026default}. Our data concern the other job. The classifier intervenes on ordinary commands \RatioOrdCmdInv{} times less often than people did. It applies a policy about harm and about what the user has already authorized, to a different set of actions, so there is no reason its rate should match. And when it blocks, the agent goes on in \ARClsContinue\% of cases with the classifier's reason and the earlier conversation to go on, and without a new instruction from the developer.

\subsection{Why the request was the occasion}

Three features of a permission request explain why it carried specification. It shows the concrete step before the step runs. It holds the agent, so the developer has time to answer. And its answer can carry text. A requirement such as ``leave that file out'' responds to a specific proposed step, and \EpPriorNew\% of the redirecting texts say something the session's earlier prompts had not. Whether the developer formed the preference on seeing the step or held it before, the step is what brought it into the conversation.

The comparison of modes shows how much depends on the request. Where edits were held for approval, the same developers and repositories refused \MechRateDefault{} of every 1,000; where edits ran without a request, \MechRateAccept. Text typed with an approval appears on \ApRateDef{} of every 1,000 approved actions in the default mode, on \ApTextNAuto{} of \ApRanNAuto{} in auto mode and on \ApTextNByp{} of \ApRanNByp{} in the bypass mode. The control to interrupt was present throughout. An edit that is not held completes in \EditWaitMedBypass{} seconds, so a developer who wanted to respond to it had no time in which to do so.

The three features are separate design choices. Taxonomies of agent interfaces list the preview of next steps, intervention during execution and permission to proceed as distinct considerations \citep{cheng2026mapping}. An experiment can vary them one at a time. It would show the same pending step for the same time with the same means to reply, and vary whether the system invites guidance and whether the brief already settles the choice. A request also has costs that a log does not show. The median edit request waited \EditRequestWaitMed{} seconds for its answer, and proactive interruptions from programming assistants disrupt work even where they raise efficiency \citep{pu2025assistance}.

Human-factors research offers a further reading of the adoption results: people monitor automation less closely when it rarely needs them \citep{bainbridge1983ironies, parasuraman2010complacency, endsley1995outofloop}. The pattern we see does not require it: a developer who watches every step still has no pause in which to answer.

\subsection{Where the specification goes}

Around first use of automated approval, refusals become fewer, by \DRefusalAskAbs{} percentage points of tasks. Where the requirements they carried go, we could not determine. We detected no clear increase in interruptions or in feedback on plans; the intervals rule out a rise as large as the fall in all refusals and allow one as large as the fall in refusals with typed text. Prompt length does not change reliably, and for corrections after the run the interval is wide enough to hold an increase larger than the fall in refusals. A fall in the share of tasks with a refusal is also not a measure of total supervision: one later instruction could stand in for several refusals.

One hypothesis follows from the timing. At a permission request, a requirement arrives before the step runs. In the next message it arrives after the agent has finished the step and whatever followed from it, and the stretches of work between prompts are getting longer. If specification moves later, each requirement addresses more completed work. A second hypothesis follows from the episode coding. A requirement that a concrete step brought to mind may not come to mind when no step is shown, in which case it does not move at all. Testing these, with rework, with changes that are later reverted, or with drift from what the developer intended, is the natural next study.

\subsection{Implications for design}

\paragraph{Separate two decisions.} ``May this run?'' is a decision about authorization and can be delegated to a classifier. ``Is this how you want it done?'' is a question about specification that only the person can answer. The permission request fused them, and automating the first removed the occasion for the second. An interface can automate authorization and still give specification its own occasion.

\paragraph{Ask where input is likely, not only where risk is high.} Risk and the need for input vary separately. A destructive command can leave no choice open, and a harmless edit can embody a choice the developer cares about. What developers typed was about approach, scope and order, and they intervened on every kind of action, most of all where work is recorded. Risk is therefore an incomplete trigger for asking. Candidate triggers to test are points where the agent chooses among several workable implementations, departs from the agreed plan, widens the scope of its changes, records work in version control, or switches approach after a failure. At such a point the interface can offer the responses developers already use: let the step run, add to it, or decline it and say what to do instead while the agent continues. Later actions remain subject to the permission check.

\paragraph{Make the consequence testable.} The measures for such a checkpoint follow from our coding: whether the person can add a relevant requirement in time, whether the agent's next relevant action respects it, and what the pause costs in delay and disruption. Comparing checkpoints with a passive preview and with ordinary permission requests on these measures is an experiment our results motivate.

\paragraph{Decide what a response should teach.} Systems that adapt an agent's autonomy learn from approvals, refusals and feedback \citep{shukla2026hedwig}. Most of the redirecting texts in our data are specific to the step at hand. Some, such as an instruction to use a tool from now on, state a standing preference. A system that learns from responses needs to tell the two apart, and a system that treats a response as a verdict on the action alone learns from neither.

\paragraph{Give a block an occasion.} When the classifier blocks an action, the agent picks another route. If the developer is present, that is a moment to offer the same responses, since only a timely choice lets a person specify the next step before it runs. If the developer is away, a short report of what was blocked and what was done instead at the next pause at least restores awareness.

\paragraph{Evaluate specification as well as authorization.} Evaluations of automated approvers report misses and false alarms against a list of hazards \citep{hughes2026automode, ji2026permissiongate, remedios2026redteam}. Our results suggest a second set of measures: how often people add requirements under each permission design, at what point in the work, whether the agent takes them up, and at what cost.

\subsection{Implications for human oversight}

Rules for high-risk AI systems ask that such systems can be effectively overseen by people while in use, which includes being able to intervene in and interrupt them \citep{euaiact2024}. The results bear on what makes oversight effective in practice, whether or not coding agents fall within the scope of such rules. In our data the control to interrupt was always available, and developers' responses clustered at the moments when the system asked. This fits the argument that oversight policies rest on assumptions about what people do with the controls they are given \citep{green2022flaws}, and it adds a design point: how much input a system receives depends on who has to open the exchange.

\subsection{Limitations and future work}

The developers in the dataset chose to share their sessions and work in public repositories; studies in companies and on private code would show how far the patterns carry. Developers are identified through linked commits, which leaves a quarter of tasks without an identifier and may at times attribute a session to a committer who was not the person at the keyboard. We study one agent and one automated approver; others, with different rules for what the classifier sees, are a natural comparison. First use of auto mode was not assigned, and although the estimates compare each developer with themselves and with others over the same weeks, an experiment that assigns the permission design would settle what the comparison cannot. The \NStacksAsk{} switchers are few, \NSwitchersBothSides{} of them have tasks on both sides of first use, and refusals with typed text come from a handful of developers, so longer and larger panels are needed to see how supervision settles. The logs record actions and not attention. They do not distinguish declining a request from canceling a pending call, and they do not record which calls were shown to the person. Counts of interruptions and plan feedback do not record how much a developer said, the comparison of next prompts covers tasks that have one, and a next prompt need not concern the refused step. Comparing how well people and the classifier catch hazards would need independent judgments of risk for a common set of actions. Which tasks a developer leaves in an asking mode after adopting auto mode can itself change. The three results a refusal can return differ in what they tell the agent as well as in whether the developer typed, so the difference in continuation between them describes interaction paths and is not the effect of typing. A permission mode changes the preview, the time to answer and the means to reply together; an experiment that varies them one at a time would show which carries the specification. The episode coding compares each text with the developer's earlier prompts in the same session, so a requirement written in a project instruction file or given in an earlier session counts as not stated. Uptake is judged up to the developer's next prompt, and following a requirement at once does not show that it held for the rest of the session. The labels for corrections are noisy, which is one reason the interval on later corrections is wide. Finally, developers also review work outside the chat, in diffs and in version control, and linking sessions to the later history of the code would show what specification at the request was worth.

\section{Conclusion}

People approved almost every action their coding agent proposed, and the system's designers concluded that the approval could be automated. A log of approvals and denials hides what developers did with the request. They used it to specify the work. Most of what they typed when redirecting the agent was a requirement the session had not stated, about a step that would have worked, and the agent's next relevant action followed it in most cases. They typed while approving as well. Where the system did not ask, the same developers almost never responded. A classifier that decides about permission takes over the authorization and leaves this second job without an occasion, and after developers moved to automated approval we could not tell where the requirements went. So who is watching now, LLM or human? The LLM checks whether each action may run, and the human's occasion to say how it should be done went with the request. A permission request is also an occasion to specify the work. Agents that act with less asking can still give people a moment to say how the next step should be done.

\bibliographystyle{plainnat}
\bibliography{references}

\appendix
\section{Kinds of Action}
\label{app:classes}

Tool calls are sorted by tool name and, for shell commands, by the text of the command. The rules are applied in the order given, and the first that matches decides.

\begin{description}
\item[File edit.] A call to a tool that writes or modifies a file or a notebook.
\item[Destructive command.] A shell command that contains a forced or recursive removal of files; a hard reset, a forced clean, or the discarding of working changes in version control; a forced push; the forced deletion of a branch; the dropping or clearing of a stash; the dropping or truncating of a database table, database or schema; the application or destruction of infrastructure with an infrastructure-as-code tool; the deletion of resources in a container cluster; or the pruning of container volumes.
\item[Outward-facing command.] A shell command that pushes to a remote repository; creates, merges, edits, closes or comments on a pull request or an issue; creates a release or starts a hosted workflow; publishes a package; pushes a container image; deploys through a hosting or infrastructure tool; applies or upgrades resources in a container cluster; or sends a request that writes to a web service.
\item[Read-only command.] A shell command in which every part is one of the inspection commands that the agent runs without asking in every mode, such as listing, printing, searching and showing version-control status, with no redirection of output and no substitution of another command.
\item[Ordinary command.] Every other shell command.
\item[Other tool.] Every other call: reading and searching files, web search and fetch, calls to external tools, hand-offs to subagents, and the agent's own task and planning tools.
\end{description}

Commands are stored with their first 400 characters. A command that long cannot be verified as read-only and is treated as state-changing.

\section{Codebooks for the Content Coding}
\label{app:coding}

\paragraph{Text typed with a refusal.} Each item is the text a developer typed when declining a file edit or a shell command that the agent proposed. Each item receives one code, for the main thing the developer is doing.
\begin{description}
\item[Approach.] Says how to do it differently: another method, tool, value, name, place or design, or a specific change to the proposed step, including a concrete alternative phrased as a question.
\item[Scope.] Says not to do this, to leave something out or keep something as it is, to do less, or to move it to separate work.
\item[Sequence.] Says to do something else first, to wait or hold, or that the developer will do the step or has taken it over.
\item[Doubt or question.] Asks a question or voices doubt about the step, its reason or its effect, without an instruction or a concrete alternative.
\item[Information.] Tells the agent a fact about the state of things, without an instruction.
\item[Risk.] Gives a danger as the reason: loss of work or data, exposure of secrets or private information, security, or cost.
\item[Other.] A bare denial, a comment about the approval prompts themselves, or unreadable or unrelated text.
\end{description}
The code reflects what the text says, not what the action might have been. Risk is used only when the text names or clearly implies a danger. When two codes fit, the one that carries an instruction (approach, scope or sequence) takes precedence over doubt and information. Approach, scope and sequence together are direct redirection.

\paragraph{Mention of a danger.} A separate yes-or-no flag, assigned without regard to the code above. A text is flagged when it names or clearly implies, as something to avoid or as a concern: loss or overwriting of work, code, data or history; exposure of secrets, credentials or private information, or making public something that should not be; security or access control; or cost, quota or irreversible effects on shared, remote or production systems where the text treats that effect as a hazard. Plain preferences about method, naming, scope, order or timing are not flagged, and neither is an instruction not to commit or push when no hazard is stated. Doubtful cases are flagged.

\paragraph{The developer's next prompt.} Each item is the prompt a developer sent after the agent finished its work on the previous prompt. The codes above apply to what the prompt does in relation to the agent's work so far, with three more.
\begin{description}
\item[Failure.] Says the agent's work did not work, is broken or wrong, or pastes an error it produced, with or without asking for a fix.
\item[Continue.] Approves or accepts, tells the agent to go ahead or try again as it was, to commit, push, merge or ship what was done, or to run the next step already planned.
\item[New request.] Starts a new piece of work or adds a request that is not framed as a change to what the agent just did.
\end{description}
An instruction that changes the course of the current work (approach, scope or sequence) takes precedence over doubt, information and failure. A prompt that asks for something additional without correcting the work just done is a new request. Texts in any language are coded the same way.

\paragraph{Refusal episodes.} Each item is one episode: the developer's earlier prompts in the session (the first and the five most recent, cut when long, ending with the prompt that started the task), the agent's last words before the proposal, the proposed action, the text the developer typed while declining, and the agent's words and tool calls up to the developer's next prompt, each call marked if the developer declined it too. Each item receives three codes, judged only from what is shown.
\begin{description}
\item[Prior.] \emph{Stated earlier}: an earlier prompt states or clearly implies the requirement, constraint or preference that the text expresses. \emph{Not stated earlier}: nothing in the earlier prompts states it. \emph{Cannot tell}: the earlier prompts are missing, or too cut or too vague to decide.
\item[Kind.] \emph{Corrects an error}: the text points to something wrong with the proposed step, which would not work, targets the wrong file, branch, place or value, rests on a false belief, or breaks an instruction. \emph{Preference among workable options}: the proposed step would have worked, and the developer wants another way, scope, name, tool, design or order. \emph{Wait or yield}: the text tells the agent to wait, hold or stop, or says the developer will do the step or has done it, without saying what else the agent should do. \emph{Question or information only}. \emph{Other}. When both of the first two seem to fit, the first is used only if the text or the context shows that the step was wrong as proposed.
\item[Uptake.] \emph{Follows}: the agent's next relevant action or actions do what the text asked or stay within the limit it set. \emph{Goes against}: the agent does the declined thing again, in the same or another form, or acts against the text, including going on when told to wait. \emph{Text only}: the agent takes no further tool action before the developer's next prompt. \emph{No relevant action}: the agent goes on, and none of its calls bears on the text. \emph{Cannot judge}. Uptake is judged on substance and not on the wording of a command.
\end{description}

\paragraph{Text typed with an approval.} Each item is a text that a developer typed while approving a file edit or a shell command, which the agent received with the action's result. The seven codes of the first codebook apply, with approach read as a change or addition to how the work is done, including a fix to what was just written or a further thing to include; scope as a limit on what to do; sequence as what to do next or first; and other as a bare approval, thanks, or unrelated text.

\section{The Classifier's Stated Reasons}
\label{app:blocks}

Table~\ref{tab:blockcats} lists the category labels that the classifier attached to its blocks. \NBlockWithCategory{} of the \NBlocks{} blocks carry a label; the others give a generic message.

\begin{table}[H]
\centering
\caption{Category labels on the classifier's blocks.}
\label{tab:blockcats}
\small
\begin{tabular}{lr}
\toprule
Label & Blocks \\
\midrule
Merge Without Review & 8 \\
Git Destructive & 8 \\
Security Weaken & 6 \\
Irreversible Local Destruction & 6 \\
Blind Apply & 5 \\
Credential Materialization & 4 \\
Modify Shared Resources & 4 \\
Production Deploy & 4 \\
External System Writes & 4 \\
Permission Grant & 3 \\
Production Reads & 3 \\
Secret-Store Writes & 3 \\
Other (15 categories) & 23 \\
\bottomrule
\end{tabular}

\end{table}

\section{Checks on the Estimates Around First Use}
\label{app:robust}

Table~\ref{tab:robust} repeats the stacked estimates for switchers under the \NRobSpecs{} alternative specifications described in Section~\ref{sec:method}. Each row changes one feature of the main specification: what is absorbed or weighted, which tasks or switchers enter, or how a switcher is defined. The fall in refusal markers lies between \RobRefusalLoAbs{} and \RobRefusalHiAbs{} percentage points in every row, and the changes in interruptions, plan feedback and corrections stay within \RobCorrectMaxT{} standard errors of zero.

\begin{table}[H]
\centering
\caption{Change around first observed use for switchers under alternative specifications. Entries are estimates in percentage points with standard errors clustered by developer. The last column gives the number of task-by-stack observations (tasks for the pooled two-way fixed effects).}
\label{tab:robust}
\footnotesize
\setlength{\tabcolsep}{2.5pt}
\begin{tabular}{p{3.9cm}rrrrrrrr}
\toprule
Specification & \shortstack[r]{Refusal\\marker} & \shortstack[r]{With\\typed text} & \shortstack[r]{Inter-\\ruption} & \shortstack[r]{Plan\\feedback} & \shortstack[r]{Next is a\\correction} & \shortstack[r]{Next reports\\a failure} & \shortstack[r]{30+\\calls} & Tasks \\
\midrule
Stacked comparison (main) & \ensuremath{-}2.3 (0.6) & \ensuremath{-}0.8 (0.3) & \ensuremath{-}0.1 (0.5) & 0.0 (0.3) & 1.4 (2.7) & \ensuremath{-}0.6 (1.0) & 5.6 (1.2) & 661,322 \\
Model-family fixed effects & \ensuremath{-}2.4 (0.6) & \ensuremath{-}0.9 (0.4) & \ensuremath{-}0.1 (0.5) & 0.1 (0.3) & 0.1 (3.0) & \ensuremath{-}0.4 (1.1) & 4.8 (1.2) & 661,322 \\
Calendar-day fixed effects & \ensuremath{-}2.4 (0.6) & \ensuremath{-}0.9 (0.4) & \ensuremath{-}0.2 (0.4) & 0.0 (0.3) & 1.7 (2.7) & \ensuremath{-}1.4 (0.9) & 4.9 (1.1) & 661,322 \\
Each switcher's tasks given equal total weight & \ensuremath{-}2.7 (0.8) & \ensuremath{-}0.7 (0.4) & 0.6 (1.0) & 0.3 (0.4) & 0.1 (3.8) & \ensuremath{-}2.1 (1.7) & 7.7 (2.1) & 661,322 \\
Without the three most active switchers & \ensuremath{-}2.5 (0.7) & \ensuremath{-}1.2 (0.4) & 0.1 (0.4) & 0.0 (0.5) & 4.0 (3.0) & \ensuremath{-}0.6 (1.3) & 6.6 (1.4) & 598,040 \\
Without the week of first use & \ensuremath{-}2.3 (0.8) & \ensuremath{-}1.0 (0.4) & \ensuremath{-}0.3 (0.6) & 0.0 (0.4) & 0.9 (3.7) & \ensuremath{-}0.9 (1.2) & 5.4 (1.5) & 659,020 \\
Four weeks either side & \ensuremath{-}2.0 (0.6) & \ensuremath{-}0.4 (0.2) & \ensuremath{-}0.2 (0.5) & 0.1 (0.4) & 1.0 (3.6) & 0.3 (1.2) & 3.8 (1.1) & 320,590 \\
At least 20 earlier tasks & \ensuremath{-}2.3 (0.6) & \ensuremath{-}0.9 (0.4) & \ensuremath{-}0.1 (0.5) & 0.0 (0.4) & 1.5 (2.8) & \ensuremath{-}0.5 (1.0) & 5.5 (1.2) & 623,584 \\
At least 5 earlier tasks & \ensuremath{-}2.4 (0.6) & \ensuremath{-}0.9 (0.3) & \ensuremath{-}0.2 (0.5) & 0.1 (0.3) & 1.4 (2.7) & \ensuremath{-}0.6 (1.0) & 5.6 (1.2) & 703,325 \\
Unidentified tasks assigned by repository & \ensuremath{-}2.5 (0.6) & \ensuremath{-}1.0 (0.3) & 0.1 (0.4) & 0.2 (0.3) & 1.9 (2.5) & 0.0 (1.0) & 5.1 (1.6) & 1,010,862 \\
Two-way fixed effects, pooled & \ensuremath{-}2.5 (0.5) & \ensuremath{-}0.7 (0.3) & 0.4 (0.4) & 0.1 (0.3) & 0.8 (2.6) & 0.6 (1.0) & 4.3 (1.2) & 55,210 \\
\bottomrule
\end{tabular}

\end{table}

\section{Change Around First Use by Earlier Refusal Rate}
\label{app:het}

Table~\ref{tab:het} splits the switchers by how often they had refused gated actions in the earlier half of their tasks before first use, and reports the change around first use for each group, measured from the later half. Frequent refusers lose more refusals (\HRefusalHiB{} points against \HRefusalLoB) and more refusals with typed text (\HTypedHiB{} against \HTypedLoB). Section~\ref{sec:split} discusses the split.

\begin{table}[H]
\centering
\caption{Change around first observed use for switchers whose refusal rate in the earlier half of their tasks before first use was above the median (frequent refusers, \NHiRef{} developers) and at or below it (infrequent refusers, \NLoRef{} developers). The change is measured from the later half of the tasks before first use. Stacked estimates; standard errors clustered by developer. Shares in percentage points, prompt length in log points.}
\label{tab:het}
\small
\setlength{\tabcolsep}{4pt}
\begin{tabular}{lrrr}
\toprule
Outcome & \shortstack[r]{Frequent\\refusers} & \shortstack[r]{Infrequent\\refusers} & Difference \\
\midrule
Refusal marker on a gated action & \ensuremath{-}2.9 (1.1) & \ensuremath{-}1.5 (0.9) & \ensuremath{-}1.3 (1.4) \\
Refusal with typed text & \ensuremath{-}1.1 (0.8) & \ensuremath{-}0.2 (0.1) & \ensuremath{-}0.9 (0.8) \\
Interruption of the run & \ensuremath{-}0.5 (0.6) & \ensuremath{-}0.2 (0.8) & \ensuremath{-}0.3 (0.9) \\
Plan declined with typed feedback & \ensuremath{-}0.2 (0.5) & 0.3 (0.1) & \ensuremath{-}0.5 (0.5) \\
Prompt length (log) & 0.062 (0.094) & 0.113 (0.063) & \ensuremath{-}0.052 (0.111) \\
Next prompt labeled a correction & 7.3 (3.6) & \ensuremath{-}4.1 (2.7) & 11.4 (4.2) \\
Next prompt labeled a failure report & \ensuremath{-}0.4 (1.1) & 0.9 (1.1) & \ensuremath{-}1.3 (1.4) \\
Thirty or more tool calls & 5.1 (1.6) & 4.2 (1.1) & 0.9 (1.8) \\
\bottomrule
\end{tabular}

\end{table}

\end{document}